\newif\ifelsevierclass
\IfFileExists{elsarticle.cls}{
  \elsevierclasstrue
  \documentclass[preprint,12pt]{elsarticle}
}{
  \elsevierclassfalse
  \documentclass[12pt]{article}
  \usepackage[numbers]{natbib}
}

\usepackage{amsmath,amssymb,amsthm,mathtools}
\usepackage{booktabs}
\usepackage{float}
\usepackage{placeins}
\usepackage{graphicx}
\usepackage{xcolor}
\usepackage{hyperref}
\usepackage{enumitem}
\usepackage[margin=1in]{geometry}

\hypersetup{colorlinks=true,linkcolor=blue,citecolor=blue,urlcolor=blue}

\newtheorem{theorem}{Theorem}
\newtheorem{proposition}{Proposition}
\newtheorem{lemma}{Lemma}

\theoremstyle{definition}

\newcommand{\appref}[1]{\ifelsevierclass\ref{#1}\else Appendix~\ref{#1}\fi}

\newcommand{\hF}{h^{\mathrm{F}}}
\newcommand{\hS}{h^{\mathrm{S}}}
\newcommand{\approaches}{\mathcal{L}}
\newcommand{\vehicles}{\mathcal{I}}
\newcommand{\seqset}{\mathcal{S}}
\newcommand{\pseqset}{\mathcal{S}_{\Pi}}
\newcommand{\partitionP}{\Pi}

\newcommand{\pospart}[1]{\left[#1\right]_{+}}

\begin{document}

\ifelsevierclass
\journal{Transportation Research Part B: Methodological}
\begin{frontmatter}

\title{Performance-Guaranteed Dimension Reduction for Vehicle Scheduling at a Shared Conflict Area}

\author[uw]{Keke Long}
\author[uw]{Hang Zhou}
\author[uw]{Shixiao Liang}
\author[uw]{Xiaopeng Li\corref{cor1}}
\ead{xli2485@wisc.edu}
\cortext[cor1]{Corresponding author.}
\affiliation[uw]{organization={Department of Civil and Environmental Engineering, University of Wisconsin--Madison},
  city={Madison},
  state={WI},
  country={USA}}

\begin{abstract}
Vehicle platooning reduces the dimension of the vehicle scheduling problem but restricts admissible passing sequences and may increase delay. However, how much optimality may be sacrificed through such aggregation remains insufficiently understood. For a single conflict area with mutually conflicting approaches, we bound the increase in minimum average delay per vehicle. With fixed safety headways, this bound depends only on the maximum platoon size and the maximum allowed gap between the earliest entry times of successive vehicles in a platoon. It holds for all arrival patterns and finite system sizes under first-in-first-out service on each approach. Based on this finding, we consider a platoon formation rule that incorporates both factors. We further prove that the derived bound is asymptotically tight as the maximum platoon size increases. In paired static experiments, platooning substantially reduced Gurobi solver time with only a slight increase in delay. In rolling simulations, platooning reduced average waiting time per vehicle by 40.9\% and 13.8\% under two representative scenarios compared with vehicle-level scheduling. In reinforcement learning experiments, platooning reduced inference time by 20--24\% with only a 5.7\% increase in mean delay.
\end{abstract}


\end{frontmatter}
\else
\title{Performance-Guaranteed Dimension Reduction for Vehicle Scheduling at a Shared Conflict Area}
\author{Keke Long$^{a}$, Hang Zhou$^{a}$, Shixiao Liang$^{a}$, Xiaopeng Li$^{a}$%
  \thanks{Corresponding author. \href{mailto:xli2485@wisc.edu}{xli2485@wisc.edu}}\\
  \small $^{a}$Department of Civil and Environmental Engineering,\\
  \small University of Wisconsin--Madison}
\date{}
\maketitle
\begin{abstract}
Vehicle platooning reduces the dimension of the vehicle scheduling problem but restricts admissible passing sequences and may increase delay. However, how much optimality may be sacrificed through such aggregation remains insufficiently understood. For a single conflict area with mutually conflicting approaches, we bound the increase in minimum average delay per vehicle. With fixed safety headways, this bound depends only on the maximum platoon size and the maximum allowed gap between the earliest entry times of successive vehicles in a platoon. It holds for all arrival patterns and finite system sizes under first-in-first-out service on each approach. Based on this finding, we consider a platoon formation rule that incorporates both factors. We further prove that the derived bound is asymptotically tight as the maximum platoon size increases. In paired static experiments, platooning substantially reduced Gurobi solver time with only a slight increase in delay. In rolling simulations, platooning reduced average waiting time per vehicle by 40.9\% and 13.8\% under two representative scenarios compared with vehicle-level scheduling. In reinforcement learning experiments, platooning reduced inference time by 20--24\% with only a 5.7\% increase in mean delay.
\end{abstract}
\fi

\section{Introduction}
\label{sec:introduction}

Vehicle scheduling is a fundamental problem in intelligent transportation systems. It determines the order and timing with which vehicles from competing approaches pass a shared conflict area while maintaining safety and improving traffic efficiency. The same scheduling structure appears at signalized intersections, unsignalized intersections, freeway merging areas, work zones, roundabouts, and other locations where multiple traffic streams compete for a mutually exclusive spatial resource \citep{yu2017optimization,soleimaniamiri2020joint,rios2017automated,martingasulla2021traffic}. In connected and automated vehicle environments, vehicle-to-vehicle and vehicle-to-infrastructure communication further enables vehicles to negotiate conflict-free passing orders and trajectories in real time \citep{chen2016cooperative,li2006cooperative,liu2019trajectory}. Consequently, vehicle scheduling provides an important foundation for real-time traffic control and cooperative driving at general conflict areas.

Vehicle scheduling problems are often formulated as mixed-integer linear programs. In a vehicle-level formulation, each vehicle is represented by timing variables, while binary variables determine the relative order of vehicles from conflicting approaches. Safety constraints enforce the minimum following headway between vehicles from the same approach and the minimum switching headway between vehicles from different approaches. Such formulations can produce globally optimal schedules when solved to proven optimality. However, their computational burden grows rapidly with the number of vehicles because the number of pairwise ordering decisions increases approximately quadratically, while the corresponding branch-and-bound search can grow much faster \citep{chen2016cooperative,nemhauser1988integer}. This scalability limitation is especially important in online control, where a central scheduler may have only a few seconds to return a usable solution.

To meet tight planning deadlines, researchers have developed rules for coordinating vehicles at conflict points. These rules help determine the passing order at freeway merges~\citep{gao2022merging,rios2017automated}, roundabouts~\citep{debada2016autonomous,long2023roundabouts,martingasulla2021traffic}, and intersections~\citep{liu2019trajectory}. Another approach is to search selectively among possible passing orders. For example, \citet{xu2020tree} combine Monte Carlo tree search with heuristic rules to find a near-optimal order within a short planning interval.

Platooning reduces the number of ordering decisions before scheduling begins. A scheduler can treat consecutive vehicles from the same approach as a single unit \citep{bashiri2017platoon,xu2019grouping}. This simplification has a cost. If a vehicle on another approach is ready to pass while the next member of a platoon is still approaching, the scheduler loses the option of inserting that vehicle inside the platoon. Even an optimal schedule for the resulting blocks can therefore impose more delay than an optimal vehicle-level schedule for the same arrivals.

\begin{figure}[t]
  \centering
  \includegraphics[width=0.95\linewidth]{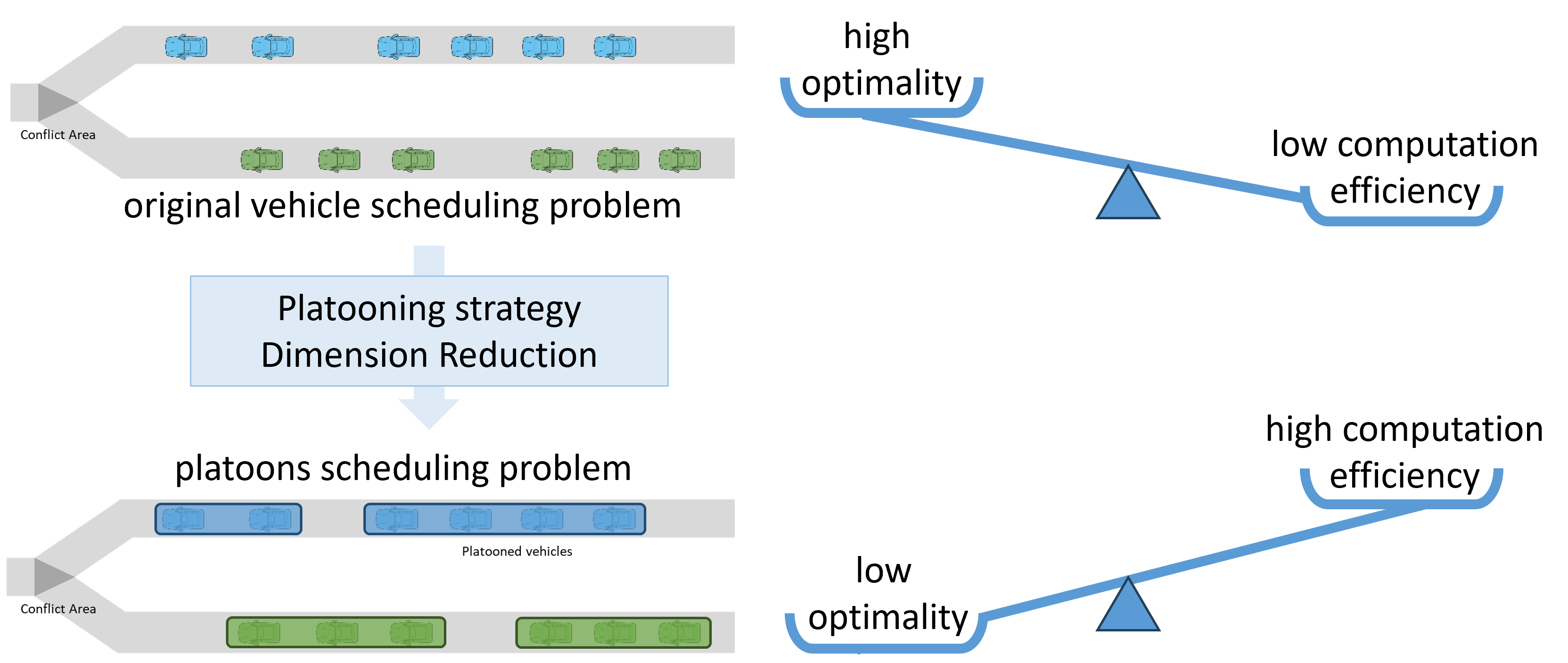}
  \caption{Conceptual illustration of vehicle-level scheduling, platoon-level scheduling, and the resulting trade-off between scheduling flexibility and computational efficiency.}
  \label{fig:platooning-tradeoff-concept}
\end{figure}

Related questions arise when aggregating demand in location models \citep{daskin1989aggregation}, coarsening graphs \citep{karypis1998fast,loukas2019graph}, or batching orders in warehouses \citep{cergibozan2019order}. In vehicle scheduling, the trade-off is between fewer cross-approach ordering variables and less freedom to interleave vehicles (Figure~\ref{fig:platooning-tradeoff-concept}).

Recent studies differ in when and how they form groups. A controller can divide a continuous stream into smaller groups \citep{chen2022grouping}, optimize platoon formation jointly with passing order and time slots \citep{deng2023formation}, or select batches within a dynamic program \citep{li2026dominance}. For grouping before scheduling, \citet{zheng2024maximum} suggest combining a headway threshold with a maximum platoon size, and \citet{peng2026merging} use feasible merging windows and a size limit to form platoons before sequencing. A related line of work analyzes the delay incurred by a given sequencing policy. \citet{cheng2024sequencing} derive stability conditions and delay bounds under stochastic arrivals. \citet{long2022platooning} study platoon-based scheduling at a shared conflict area and suggest that the increase in minimum delay due to grouping is bounded.

\emph{Given only a limit on adjacent release gaps within a platoon and a maximum platoon size, how much can platooning increase the minimum average delay per vehicle?} We seek a bound that holds for every admissible arrival pattern and every finite system size. To isolate the cost of grouping, we compare two optima for the same vehicles and release times. Both preserve first-in-first-out (FIFO) order on each approach. Only the platoon schedule requires each prescribed block to pass consecutively.

Our main contribution is a deterministic upper bound on this difference. Consider a single shared resource with mutually conflicting approaches and fixed following and switching headways \(0<\hF<\hS\). Suppose each platoon contains at most \(P\) consecutive vehicles from one approach, and adjacent release times within each platoon differ by at most \(\delta\). For every such partition \(\Pi\), we prove
\[
  0\le D_\Pi^*-D^*\le (P-1)\pospart{\delta-\hF},
\]
where \(D_\Pi^*\) and \(D^*\) are the minimum average delays with and without platoon continuity, respectively, and \(\pospart{x}=\max\{x,0\}\). The bound can be evaluated before any arrivals are observed. The proof constructs auxiliary release times for which continuity is lossless and bounds the change in total passing time induced by this construction.

For \(P\ge 2\), we show that \(\hF\) is the largest release-gap threshold that guarantees zero loss uniformly over all finite sizes. We also prove that the supremum of the loss over all admissible instances and partitions equals the bound when \(0<\delta-\hF\le\hF/(P-1)\). Headway-based Platoon joins successive vehicles on the same approach whenever their release gap does not exceed \(\delta\). Proposed Platoon applies the same rule subject to a maximum platoon size of \(P\). For any fixed \(\delta>\hF\), Headway-based Platoon can incur unbounded average-delay loss even on two approaches. For Proposed Platoon, as \(P\) increases at fixed \(\delta>\hF\), the ratio of the worst-case loss over all finite systems to the bound tends to one. The guarantee concerns optimal static schedules. Computational savings and performance under deadlines are empirical questions.

Section~\ref{sec:formulation} defines the scheduling model and aggregation loss. Section~\ref{sec:theory} establishes the uniform bound, the role of the size limit and the sharpness results. Section~\ref{sec:dimension-reduction} relates the two limits to the ordering dimension and shows how a single FIFO scan enforces them. Section~\ref{sec:experiments} evaluates static aggregation loss and Gurobi solver time. Section~\ref{sec:rolling} compares rolling decisions with detection at release and with advance observation of approaching vehicles. Section~\ref{sec:learning-static} examines inference time and delay for learned policies on static batches. Section~\ref{sec:conclusion} discusses the supported conclusions and remaining validation.

\section{Problem Formulation}
\label{sec:formulation}

This section formulates vehicle scheduling at a general conflict area and then introduces platoon-based dimension reduction. The presentation follows the physical order of the problem: vehicles first arrive from mutually conflicting approaches, a passing sequence determines how they use the shared conflict area, and a contiguous platoon partition restricts the admissible passing sequences.

\subsection{General conflict area and vehicles}

Let \(\approaches=\{1,\ldots,L\}\) denote the set of mutually conflicting approaches. Approach \(l\in\approaches\) contains \(n_l\) vehicles indexed in FIFO order by \((l,i)\), where \(i=1,\ldots,n_l\). The complete vehicle set is
\begin{equation}
\vehicles=\{(l,i):l\in\approaches,\ i=1,\ldots,n_l\},
\end{equation}
and the total number of vehicles is
\begin{equation}
N=\sum_{l\in\approaches}n_l.
\label{eq:total-vehicles}
\end{equation}

Let \(r_{l,i}\) denote the earliest time at which vehicle \((l,i)\) can enter the conflict area if it is not delayed by a preceding vehicle or a vehicle from another approach. These earliest passing times are also referred to as release times. They are assumed to respect the physical FIFO order on each approach:
\begin{equation}
r_{l,i}\le r_{l,i+1},
\qquad l\in\approaches,\quad i=1,\ldots,n_l-1.
\label{eq:fifo-release-times}
\end{equation}
This assumption allows equal release times and any finite real time origin. We consider a finite nonempty batch with positive counts on its included approaches. The conflict area is a single shared resource: all different approaches conflict. Headways are constant, and the model has no prescribed prior-resource state, deadlines, downstream blocking, or trajectory constraints.

\begin{figure}[t]
  \centering
  \includegraphics[width=0.95\linewidth]{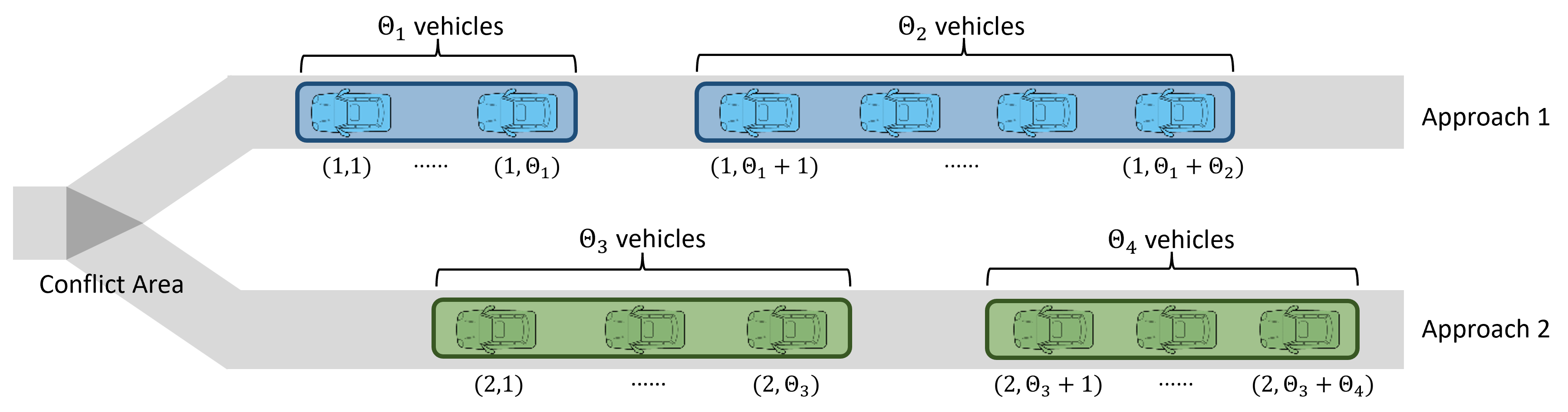}
  \caption{Illustration of vehicles approaching a shared conflict area. Vehicles are indexed by approach and FIFO position, and each approach queue may be partitioned into contiguous platoons.}
  \label{fig:general-conflict-area-platoons}
\end{figure}

Figure~\ref{fig:general-conflict-area-platoons} illustrates the indexing and partition structure for two conflicting approaches. The theoretical development and optimization framework are not restricted to two approaches.

\subsection{Passing sequences and vehicle delay}

A vehicle passing sequence is written as
\begin{equation}
s=(s_1,\ldots,s_N),
\end{equation}
where \(s_k\in\vehicles\) is the \(k\)-th vehicle to enter the conflict area. A feasible sequence is an interleaving of the approach queues that preserves FIFO order within every approach. Let \(\seqset\) denote the set of all such FIFO-feasible sequences. Thus, if vehicles \((l,i)\) and \((l,i+1)\) both appear in a sequence, \((l,i)\) must appear first.

For two consecutively scheduled vehicles \(u\) and \(v\), define the required separation
\begin{equation}
h(u,v)=
\begin{cases}
\hF, & l_u=l_v,\\
\hS, & l_u\ne l_v,
\end{cases}
\qquad 0<\hF<\hS,
\label{eq:headway-definition}
\end{equation}
where \(l_u\) denotes the approach of vehicle \(u\). The parameter \(\hF\) is the minimum following headway for consecutive vehicles from the same approach, while \(\hS\) is the minimum switching headway when the conflict area changes from one approach to another. The strict inequality reflects the additional clearance time generally required for an approach switch.

For a given sequence \(s\), let \(C_v(s)\) be the earliest feasible passing time of vehicle \(v\). The passing times are obtained recursively as
\begin{align}
C_{s_1}(s)&=r_{s_1},
\label{eq:first-completion}\\
C_{s_k}(s)&=\max\left\{r_{s_k},\ C_{s_{k-1}}(s)+h(s_{k-1},s_k)\right\},
\quad k=2,\ldots,N.
\label{eq:completion-recursion}
\end{align}
Equation~\eqref{eq:completion-recursion} uses the actual passing time of the preceding vehicle. This is necessary because delay propagates through a queue. Replacing \(C_{s_{k-1}}(s)\) with the predecessor's release time would remove this propagation and would define a different scheduling problem.

The delay of vehicle \(v\) under sequence \(s\) is \(C_v(s)-r_v\). The total and average vehicle delays are
\begin{align}
J(s)&=\sum_{v\in\vehicles}\left(C_v(s)-r_v\right),
\label{eq:total-delay}\\
D(s)&=\frac{1}{N}J(s).
\label{eq:average-delay}
\end{align}
The vehicle-level optimum is
\begin{equation}
D^*=\min_{s\in\seqset}D(s).
\label{eq:vehicle-level-optimum}
\end{equation}
The corresponding optimizer retains the full flexibility to interleave vehicles from different approaches, subject only to FIFO order and the required separations.

\subsection{Contiguous platoon partitions}

A platoon partition \(\partitionP\) divides the FIFO queue of every approach into contiguous blocks. A platoon therefore contains consecutive vehicles from one approach, and no vehicle may belong to more than one platoon. Let \(K_l\) denote the number of platoons on approach \(l\), and let
\begin{equation}
K=\sum_{l\in\approaches}K_l
\label{eq:total-platoons}
\end{equation}
be the total number of scheduling units after aggregation. The vehicle-level formulation is recovered when every vehicle forms a singleton platoon, so that \(K=N\).

Under partition \(\Pi\), all vehicles in the same platoon must appear consecutively in the passing sequence. Let \(\pseqset\subseteq\seqset\) denote the set of FIFO-feasible sequences satisfying this platoon-continuity requirement. The platoon-constrained optimum is
\begin{equation}
D^*_{\Pi}=\min_{s\in\pseqset}D(s).
\label{eq:platoon-optimum}
\end{equation}
The optimality gap induced by partition \(\Pi\) is
\begin{equation}
G(\Pi)=D^*_{\Pi}-D^*.
\label{eq:optimality-gap}
\end{equation}
Because \(\pseqset\subseteq\seqset\), platooning only removes feasible passing sequences and cannot improve the unrestricted optimum. Therefore,
\begin{equation}
G(\Pi)\ge 0.
\label{eq:nonnegative-gap}
\end{equation}

To describe the internal structure of a partition, let \(\mathcal{E}_{\Pi}\) be the set of internal links between consecutive vehicles assigned to the same platoon. If \(e=(a,a')\in\mathcal{E}_{\Pi}\), then \(a'\) is the immediate FIFO successor of \(a\) on the same approach. A partition with \(K\) platoons contains
\begin{equation}
|\mathcal{E}_{\Pi}|=N-K
\label{eq:number-internal-links}
\end{equation}
internal links. For each internal link, define the release-time gap
\begin{equation}
d_e=r_{a'}-r_a.
\label{eq:release-gap}
\end{equation}
Section~\ref{sec:theory} imposes a common limit \(d_e\le\delta\) on internal links and a maximum size \(P\) on each platoon. It bounds the average-delay loss using only these policy limits and the fixed physical headways, uniformly over all admissible arrivals and finite system sizes.

\subsection{Summary of notation}

Table~\ref{tab:notation} summarizes the notation used throughout the paper.

\begin{table}[H]
\centering
\footnotesize
\caption{Key notation.}
\label{tab:notation}
\begin{tabular}{p{0.17\linewidth}p{0.76\linewidth}}
\toprule
Symbol & Definition \\
\midrule
\(\approaches\) & Set of mutually conflicting approaches. \\
\(L\) & Number of approaches. \\
\((l,i)\) & Vehicle on approach \(l\) with FIFO index \(i\). \\
\(n_l\) & Number of vehicles on approach \(l\). \\
\(\vehicles\) & Set of all vehicles. \\
\(N\) & Total number of vehicles. \\
\(r_{l,i}\) & Earliest passing time, or release time, of vehicle \((l,i)\). \\
\(s\) & FIFO-feasible vehicle passing sequence. \\
\(\seqset\) & Set of all FIFO-feasible vehicle passing sequences. \\
\(C_v(s)\) & Earliest feasible passing time of vehicle \(v\) under sequence \(s\). \\
\(\hF\) & Minimum following headway between consecutive vehicles from the same approach. \\
\(\hS\) & Minimum switching headway between consecutive vehicles from different approaches. \\
\(J(s)\) & Total vehicle delay under sequence \(s\). \\
\(D(s)\) & Average vehicle delay under sequence \(s\). \\
\(D^*\) & Minimum average delay in the unrestricted vehicle-level problem. \\
\(\Pi\) & Contiguous platoon partition. \\
\(K_l\) & Number of platoons on approach \(l\). \\
\(K\) & Total number of platoons. \\
\(\pseqset\) & Set of feasible sequences satisfying platoon continuity under \(\Pi\). \\
\(D^*_{\Pi}\) & Minimum average delay under partition \(\Pi\). \\
\(G(\Pi)\) & Optimality gap \(D^*_{\Pi}-D^*\). \\
\(\mathcal{E}_{\Pi}\) & Set of internal links between consecutive vehicles in the same platoon. \\
\(d_e\) & Release-time gap associated with internal link \(e\). \\
\(\delta,P\) & Common internal release-gap limit and maximum platoon size. \\
\(H(\delta,P)\) & Uniform upper bound on optimal average-delay loss. \\
\bottomrule
\end{tabular}
\end{table}

\section{A Uniform Loss Bound for Platoon Formation}
\label{sec:theory}

The formation limits are a common release-gap threshold \(\delta\ge0\)
and a maximum platoon size \(P\in\mathbb N\), \(P\ge1\).
We bound the optimal average-delay loss uniformly over all arrival vectors
and all finite system sizes. The physical headways \(0<\hF<\hS\)
are fixed. No arrival distribution, arrival rate, vehicle count, or queue
position is an argument of the bound.

\subsection{Policy limits and the quantity being bounded}

For any instance in Section~\ref{sec:formulation}, consider a contiguous
partition \(\Pi\) satisfying
\begin{equation}
 |q|\le P\quad(q\in\Pi),\qquad
 r_{a'}-r_a\le\delta\quad((a,a')\in\mathcal E_\Pi).
 \label{eq:policy-conditions}
\end{equation}
Here \(q\) is a platoon of consecutive vehicles from one approach.
Gaps across platoon boundaries may be arbitrarily large. The scan in
Section~\ref{sec:dimension-reduction} enforces both limits directly.

To compare arrival vectors, write \(C_v(s;x)\) for the passing time under
releases \(x\), and define the optimal total passing times
\begin{equation}
 F^*(x)=\min_{s\in\seqset}\sum_v C_v(s;x),\qquad
 F^*_\Pi(x)=\min_{s\in\pseqset}\sum_v C_v(s;x).
 \label{eq:total-completion-optima}
\end{equation}
Both minima exist: the sequence sets are finite and nonempty, releases
are finite, and there are no deadlines. On the original instance \(r\),
the common release-time sum cancels, giving
\begin{equation}
 G(\Pi;r)=\frac{F^*_\Pi(r)-F^*(r)}{N}\ge0.
 \label{eq:gap-completion-difference}
\end{equation}
Using total passing times avoids comparing delay objectives with different
release-time baselines. The gap is an average delay per vehicle; its
bound must be multiplied by \(N\) to bound total delay.

\subsection{Two properties of the scheduling model}

\begin{lemma}[Lossless consecutive releases]
\label{lem:zero-loss}
If a fixed contiguous partition has every internal release gap at most
\(\hF\), every unrestricted optimal sequence satisfies its platoon
continuity constraints. Consequently \(F^*_\Pi(r)=F^*(r)\).
\end{lemma}
\begin{proof}
Suppose immediate FIFO successors \(a,a'\) on the same approach form an
internal link but are separated in a sequence:
\[
 s=[Q,a,B,a',R],\qquad B=(b_1,\ldots,b_m),\quad m\ge1.
\]
No vehicle in \(B\) is on their approach. Thus
\(s'=[Q,a,a',B,R]\) preserves every approach's FIFO order.
Let \(T=C_a(s)=C_a(s')\) and \(\Delta=\hS-\hF>0\).
Since \(r_{a'}\le r_a+\hF\le T+\hF\),
\(C_{a'}(s')=T+\hF\). Two switches around the old block \(B\) give
\[
 C_{a'}(s)\ge T+2\hS+(m-1)\hF,\qquad
 C_{a'}(s')-C_{a'}(s)\le-m\hF-2\Delta.
\]
The predecessor of \(b_1\) has the same approach as before and passes
\(\hF\) later. Induction through the maximum recursion therefore gives
\(C_{b_j}(s')\le C_{b_j}(s)+\hF\) for every \(j\).
If \(R\) starts with \(z\), then
\[
 C_{b_m}(s')+h(b_m,z)
 \le C_{b_m}(s)+\hF+\hS
 \le C_{a'}(s)+h(a',z).
\]
Taking the maximum with \(r_z\) and propagating through the unchanged
suffix shows that no vehicle in \(R\) passes later. The prefix through
\(a\) is unchanged. Summing all changes yields
\[
 \sum_v C_v(s';r)-\sum_v C_v(s;r)
 \le-m\hF-2\Delta+m\hF=-2\Delta<0.
\]
An unrestricted optimum therefore cannot separate any such link. It
already satisfies all internal adjacencies of the fixed partition.
\end{proof}

\begin{lemma}[Bounded release perturbations]
\label{lem:release-perturbation}
For a fixed FIFO sequence \(s\), if \(x_v\le y_v\le x_v+a\) for all
vehicles and \(a\ge0\), then
\begin{equation}
 C_v(s;x)\le C_v(s;y)\le C_v(s;x)+a\quad\hbox{for every }v.
 \label{eq:completion-perturbation}
\end{equation}
\end{lemma}
\begin{proof}
The first passing time equals its release. For each subsequent vehicle,
monotonicity of the maximum gives the lower inequality, while
\[
 \max\{y_v,C_u(s;y)+h(u,v)\}
 \le\max\{x_v+a,C_u(s;x)+a+h(u,v)\}=C_v(s;x)+a
\]
gives the upper inequality by induction on the preceding vehicle \(u\).
\end{proof}

\subsection{Uniform guarantee}

\begin{theorem}[Uniform policy loss bound]
\label{thm:policy-bound}
Fix \(0<\hF<\hS\), \(\delta\ge0\), and an integer \(P\ge1\).
For every finite nonempty system of mutually conflicting approaches,
every finite release vector nondecreasing within each approach, and
every contiguous partition satisfying Eq.~\eqref{eq:policy-conditions},
\begin{equation}
 \boxed{\quad 0\le G(\Pi;r)\le H(\delta,P)
       :=(P-1)\pospart{\delta-\hF}.\quad}
 \label{eq:uniform-policy-bound}
\end{equation}
This guarantee holds simultaneously for all finite \(N\) and \(L\).
\end{theorem}
\begin{proof}
Keep the partition fixed. For a platoon with releases \(r_1,\ldots,r_p\),
using local indices and \(p\le P\), define auxiliary releases backwards:
\begin{equation}
 r'_p=r_p,\qquad
 r'_j=\max\{r_j,r'_{j+1}-\hF\}
       =\max_{j\le k\le p}\{r_k-(k-j)\hF\}.
 \label{eq:backward-release-closure}
\end{equation}
The closed form follows by substitution. Since
\(r_j\le r_{j+1}\le r'_{j+1}\), both terms in the recursion are at most
\(r'_{j+1}\), and \(0\le r'_{j+1}-r'_j\le\hF\).
Across platoon boundaries, the preceding platoon's last release is
unchanged and the next platoon's first release can only increase.
Thus the auxiliary vector preserves FIFO on every approach.

For \(k\ge j\), the gap limit gives \(r_k-r_j\le(k-j)\delta\), so
\begin{align}
 0\le r'_j-r_j
 &=\max_{j\le k\le p}\{r_k-r_j-(k-j)\hF\}\notag\\
 &\le(p-j)\pospart{\delta-\hF}\le H(\delta,P).
 \label{eq:uniform-release-shift}
\end{align}
The fixed partition is lossless at \(r'\) by Lemma~\ref{lem:zero-loss}.
The formation rule is not rerun on \(r'\).

Lemma~\ref{lem:release-perturbation} gives
\(F^*_\Pi(r)\le F^*_\Pi(r')\). For an unrestricted optimizer \(s^*\)
at \(r\), it also gives
\(\sum_v C_v(s^*;r')\le F^*(r)+NH(\delta,P)\).
Consequently
\begin{equation}
 F^*_\Pi(r)\le F^*_\Pi(r')=F^*(r')
 \le\sum_v C_v(s^*;r')\le F^*(r)+NH(\delta,P).
 \label{eq:uniform-comparison-chain}
\end{equation}
Subtracting \(F^*(r)\) and dividing by \(N\) proves the upper bound.
The lower bound follows from \(\pseqset\subseteq\seqset\).
\end{proof}

The auxiliary releases are a proof device; operational arrivals and
platoons are unchanged. Evaluating \(H\) needs only the two policy limits
and the fixed following headway. The switching headway remains part of
the model and the proof of Lemma~\ref{lem:zero-loss}; its absence from
the formula does not imply that actual delay is insensitive to switching.

For \(P=1\) or \(\delta\le\hF\), the guarantee is zero. For \(L=1\),
the unique FIFO order gives zero actual loss even when \(H>0\).
The formula remains defined for \(N=1\), \(P>N\), equal releases, and
negative releases. It concerns unweighted average delay under the stated
single-resource model. Deadlines, a prescribed initial resource state,
general conflict graphs, and trajectory constraints are outside its scope.

\subsection{Sharpness near the lossless threshold}

\begin{proposition}[Worst-case sharpness in a parameter range]
\label{prop:policy-sharpness}
For every fixed \(P\ge2\), \(0<\hF<\hS\), and
\begin{equation}
 0<\delta-\hF\le\frac{\hF}{P-1},
 \label{eq:sharpness-range}
\end{equation}
the supremum of \(G\) over all finite instances and admissible partitions
equals \(H(\delta,P)\). The same supremum holds for partitions produced
by the uniform scan in Section~\ref{sec:dimension-reduction}.
\end{proposition}
\begin{proof}
Write \(p=P\), \(f=\hF\), \(s=\hS\), \(\Delta=s-f\), and
\(\varepsilon=\delta-f\). For each integer \(m\ge1\), take two queues
\begin{equation}
 r_{A_i}=(i-1)(f+\varepsilon)\ (1\le i\le p),\qquad
 r_{B_j}=s+(j-1)f\ (1\le j\le m).
 \label{eq:sharpness-arrivals}
\end{equation}
The scan groups all A vehicles into one platoon and splits B into
consecutive blocks of at most \(p\) vehicles. Every constrained sequence
has the form \(B_1,\ldots,B_k,A_1,\ldots,A_p,B_{k+1},\ldots,B_m\),
where \(k\) is an allowed block boundary, including zero and \(m\).

For \(k=0\), A vehicles pass at their releases and every B vehicle is
delayed by \((p-1)\delta\), so total delay is \(m(p-1)\delta\).
For \(k\ge1\), the first B vehicles pass at their releases,
\(C_{A_i}\ge2s+(k+i-2)f\), and each remaining B vehicle is delayed
by at least \(pf+2\Delta\). Therefore
\begin{align}
 J_k&\ge p\{2s+(k-1)f\}-\frac{p(p-1)}2\varepsilon
       +(m-k)(pf+2\Delta)\notag\\
 &=mpf+2\Delta(m-k)+p(2s-f)-\frac{p(p-1)}2\varepsilon
 >m(p-1)\delta.
 \label{eq:sharpness-grouped-lower}
\end{align}
The strict inequality follows from \((p-1)\varepsilon\le f\):
\(pf\ge(p-1)\delta\), and the remaining constant is at least
\(p(2s-3f/2)>0\). Thus \(J^*_\Pi=m(p-1)\delta\).

The unrestricted feasible sequence \(A_1,B_1,\ldots,B_m,A_2,\ldots,A_p\)
passes \(A_i\), \(i\ge2\), at \(2s+(m+i-3)f\).
These times exceed their releases because
\(2s+(m-2)f>(p-1)\varepsilon\). Its total delay is
\[
 J_{\mathrm{trial}}=(p-1)mf+2(p-1)\Delta
                   -\frac{p(p-1)}2\varepsilon.
\]
Since \(J^*\le J_{\mathrm{trial}}\),
\begin{equation}
 \frac{G(\Pi;r)}{H(\delta,P)}
 \ge1-\frac{p/2+2\Delta/\varepsilon}{m+p}.
 \label{eq:sharpness-ratio}
\end{equation}
The right side tends to one as \(m\to\infty\), while
Theorem~\ref{thm:policy-bound} gives \(G/H\le1\).
This proves the supremum statement for the scan and hence for the
larger admissible class. No exact unrestricted optimum is assumed for
the trial sequence.
\end{proof}

Consequently, the coefficient \(P-1\) cannot be reduced uniformly over
all policy settings. For a fixed \(P\ge2\), no release-gap threshold
larger than \(\hF\) guarantees zero loss over all finite sizes: choose
\(0<\varepsilon\le\min\{\delta-\hF,\hF/(P-1)\}\) in the construction
and take \(m\) large enough. Its partition is still returned by the scan
with threshold \(\delta\) and has positive loss.
For fixed \(P\ge2\) and \(\delta>\hF+\hF/(P-1)\), whether the supremum
equals \(H\) remains open.

\subsection{Why limit platoon size?}
\label{sec:cap-necessity}

A limit on each release gap still permits an arbitrarily long platoon.
To isolate the effect of the size limit, consider the FIFO scan in
Section~\ref{sec:uniform-fifo-scan}. Write \(P=\infty\) for Headway-based Platoon, which joins every pair of successive vehicles on the same approach
whose release gap is at most \(\delta\). All batches remain finite.
For fixed headways and exactly \(L\) approaches, define
\[
 W_{L,P}(\delta)=\sup_{n_1,\ldots,n_L,\,r}
 G\bigl(\Pi_{\delta,P}(r);r\bigr),
\]
where the supremum ranges over all positive finite queue lengths
and admissible release vectors, and \(\Pi_{\delta,P}(r)\) is the
partition returned by the scan.

\begin{proposition}[Loss under Headway-based Platoon and Proposed Platoon]
\label{prop:cap-necessity}
For \(0<\hF<\hS\) and any fixed \(L\ge2\),
\begin{equation}
 W_{L,\infty}(\delta)=
 \begin{cases}
  0,&0\le\delta\le\hF,\\
  +\infty,&\delta>\hF.
 \end{cases}
 \label{eq:cap-dichotomy}
\end{equation}
For every fixed \(\delta>\hF\), Proposed Platoon satisfies
\(W_{L,P}(\delta)=\Theta(P)\) as \(P\to\infty\).
\end{proposition}

For \(L\ge2\) and \(\delta>\hF\), a finite maximum platoon size is necessary for
this FIFO scan to bound the loss uniformly over all arrivals and finite
queue lengths. This claim is specific to the rule that merges every
eligible pair unless the maximum platoon size is reached.

Even two approaches suffice for unbounded loss. Suppose both receive
vehicles at the same regular intervals, each longer than \(\hF\) but no greater than \(\delta\). Serving one entire approach first leaves the
resource idle between successive vehicles while the other queue waits.
A vehicle-level schedule can alternate between shorter groups, filling
many of these gaps without switching after every vehicle.
\appref{app:cap-growth} quantifies this trade-off. The linear
growth concerns the worst case over inputs. On any given input, a
size limit that never binds leaves the partition unchanged.

\subsection{Asymptotic sharpness at a fixed release-gap threshold}
\label{sec:cap-asymptotics}

The range of exact sharpness proved in Proposition~\ref{prop:policy-sharpness}
shrinks as \(P\) increases. If the operator instead holds \(\delta\)
fixed above \(\hF\), does the bound still capture the leading term
of the worst-case loss?

\begin{theorem}[Asymptotic sharpness of the uniform bound]
\label{thm:cap-growth}
Fix \(0<\hF<\hS\), an integer \(L\ge2\), and
\(\hF<\delta\le L\hF\). As the integer maximum platoon size \(P\to\infty\),
\begin{equation}
 H(\delta,P)-W_{L,P}(\delta)=O(\sqrt P),
 \qquad
 \lim_{P\to\infty}\frac{W_{L,P}(\delta)}{H(\delta,P)}=1.
 \label{eq:cap-limit}
\end{equation}
Consequently, for every fixed \(\delta>\hF\),
the same ratio limit holds with \(W_{L,P}(\delta)\) replaced by \(\sup_{L\ge2}W_{L,P}(\delta)\).
\end{theorem}

The construction in \appref{app:cap-growth} adds a dense stream
behind the first \(P\) vehicles on each approach. The time lost while
serving the first platoon then delays nearly every subsequent vehicle.
For any fixed \(\delta>\hF\), one can choose
\(L=\lceil\delta/\hF\rceil\) once and keep it fixed as the queues grow.
In Section~\ref{sec:experiments}, the four approaches give
\(L\hF=4\)~s, exceeding the threshold of 3~s. The limit leaves exact
sharpness at the experimental maximum platoon size of four vehicles open.

\section{Simple Platoon Formation Guided by Sensitivity Analysis}
\label{sec:dimension-reduction}

The parameter sensitivities of the uniform guarantee motivate two direct
formation limits: a common release-gap threshold \(\delta\) and a maximum
platoon size \(P\). We first examine their effects, then enforce both
limits through a single FIFO scan. Offline sensitivity analysis compares
prescribed settings; the chosen limits remain fixed during operation.
The resulting platoons are the input to the downstream scheduling MILP.

\subsection{Sensitivity of the uniform loss guarantee}
\label{sec:bound-guided-formation}

For fixed physical headways, Theorem~\ref{thm:policy-bound} gives
\(H(\delta,P)=(P-1)\pospart{\delta-\hF}\).
This bound depends on the two formation limits and the following headway
\(\hF\), with the model assumption \(0<\hF<\hS\).
It does not require vehicle arrivals, batch size, approach counts, or an
arrival distribution. Although \(\hS\) does not appear in its value,
both physical headways affect actual scheduling delay.

The dependence on \(\delta\) is continuous and piecewise linear:
\begin{equation}
 \frac{\partial H}{\partial\delta}=
 \begin{cases}
  0,&\delta<\hF,\\
  P-1,&\delta>\hF.
 \end{cases}
 \label{eq:gap-sensitivity}
\end{equation}
For \(P>1\), the slope changes at \(\delta=\hF\).
Because \(P\) is an integer, its sensitivity is expressed by the
finite difference
\begin{equation}
 H(\delta,P+1)-H(\delta,P)=\pospart{\delta-\hF}.
 \label{eq:size-sensitivity}
\end{equation}
Above the lossless threshold, a larger maximum platoon size increases the cost, in
the guarantee, of relaxing the gap threshold; a larger threshold likewise increases the cost of
allowing another vehicle per platoon. More precisely, for
\(\delta\ge\hF\), \(a\ge0\), and integer \(b\ge0\),
\begin{equation}
 H(\delta+a,P+b)-H(\delta,P)
   =(P-1)a+b(\delta-\hF)+ab.
 \label{eq:joint-policy-sensitivity}
\end{equation}
The interaction term \(ab\) makes simultaneous relaxation of both
limits more costly than the sum of their changes from the original
setting when \(a,b>0\). These statements concern the uniform guarantee;
they do not imply the same sensitivities for realized delay.

\begin{figure}[!htbp]
\centering
\includegraphics[width=\linewidth]{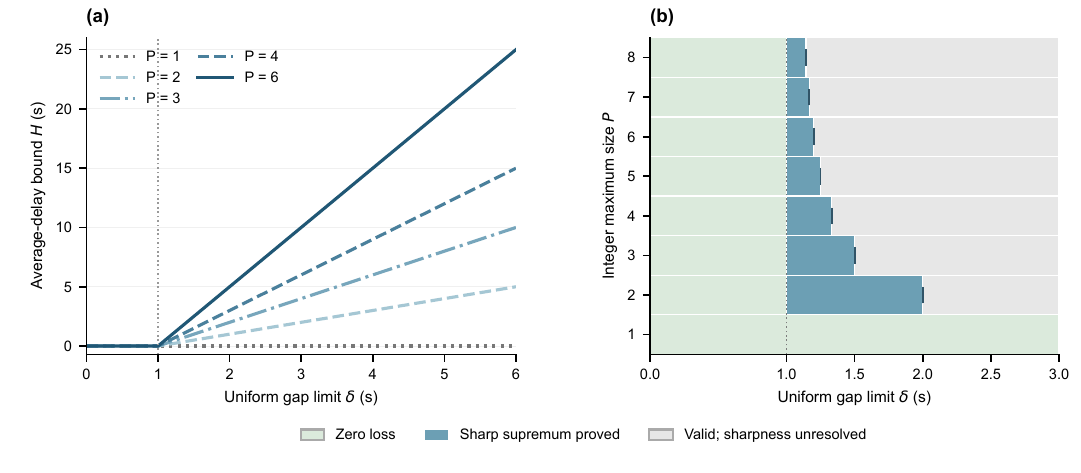}
\caption{Analytical sensitivity and established parameter regions of
\(H(\delta,P)\), with \(\hF=1\) s. (a) Bound versus gap threshold at
fixed integer maximum platoon sizes. (b) Zero loss, proved positive worst-case
sharpness, and unresolved exact sharpness at finite \(P\). The positive sharpness band is
\(0<\delta-\hF\le\hF/(P-1)\) for \(P\ge2\), including its right
boundary. These deterministic regions hold for all admissible arrivals.}
\label{fig:policy-bound-sensitivity}
\end{figure}

Figure~\ref{fig:policy-bound-sensitivity} distinguishes three parameter
regions. The guarantee is zero for \(\delta\le\hF\), and also for
\(P=1\) at every threshold. For \(P\ge2\) and
\(0<\delta-\hF\le\hF/(P-1)\),
Proposition~\ref{prop:policy-sharpness} establishes that \(H\) is the
worst-case supremum over all finite instances, including partitions
returned by the scan below. Beyond this region, exact equality for a
given finite maximum platoon size remains open. Theorem~\ref{thm:cap-growth} explains
why the slope \(\delta-\hF\) still describes the leading growth of
the worst-case loss at any fixed \(\delta>\hF\) over all finite systems.

\subsection{Formation principles from the sensitivities}

The gap threshold limits the release-time separation between consecutive
members of an indivisible platoon; the size limit determines the maximum number of
internal gaps. In Theorem~\ref{thm:policy-bound}, the auxiliary release
shift accumulates at most \(\pospart{\delta-\hF}\) per link over at
most \(P-1\) links. Their product explains the guarantee without
assuming independent, additive platoon losses.

These sensitivities motivate applying both limits to every join.
Starting at \(\delta=\hF\), increasing \(P\) can reduce the ordering
dimension while preserving zero aggregation loss. Relaxing \(\delta\)
above \(\hF\) permits additional joins at the positive guarantee
cost quantified above. Fixed limits require only gap and size comparisons.

\noindent\begin{minipage}{\linewidth}
\subsection{A single FIFO scan and its properties}
\label{sec:uniform-fifo-scan}

Given FIFO-ordered releases, a common \(\delta\ge0\), and an integer
\(P\ge1\), Proposed Platoon processes each approach independently as follows:
\begin{enumerate}[itemsep=2pt]
\item Start the current platoon with the first vehicle and set its size
to one.
\item For each subsequent vehicle \((l,i)\), append it to the current
platoon if \(r_{l,i}-r_{l,i-1}\le\delta\) and its current size is
strictly less than \(P\). Increase the size by one after appending.
Otherwise, close that platoon and start a new one with vehicle \((l,i)\).
\item After the last vehicle, close the current platoon and return all
blocks in their approach order.
\end{enumerate}
\end{minipage}\par\medskip
Equality is accepted at the gap threshold. Even a zero gap cannot
override the size limit. Setting \(P=1\) returns the original
vehicle-level scheduling problem.

\begin{proposition}[Feasibility and formation cost]
\label{prop:scan-feasibility}
The scan returns a contiguous FIFO partition satisfying
Eq.~\eqref{eq:policy-conditions}. It admits a feasible schedule and has
optimal average-delay loss at most \(H(\delta,P)\). Formation requires
\(O(N)\) time on already ordered inputs.
\end{proposition}
\begin{proof}
Each step assigns the next vehicle once, either to the current block or
to a new block on the same approach. Therefore no vehicle is omitted,
duplicated, or reordered. Every appended vehicle satisfies the gap test,
and appending only when the current size is below \(P\) preserves the
size limit. These invariants give Eq.~\eqref{eq:policy-conditions}.
Any interleaving of the blocks that preserves their order on each
approach, followed by the passing-time recursion, yields a feasible
schedule. The loss guarantee follows from Theorem~\ref{thm:policy-bound}.
There are \(N-L\) adjacent-gap checks and constant work per vehicle;
since all included approaches are nonempty, \(L\le N\), giving
\(O(N)\) total work.
\end{proof}

The scan uses constant working state per approach, apart from the
returned block boundaries. Sorting external input data is outside this
complexity statement and must be timed separately when needed.
The scalar guarantee can be evaluated once for a fixed setting.

Let \(K_l\) be the number of returned platoons on approach \(l\).
The original and reduced cross-approach ordering dimensions are
\begin{equation}
 C_0=\sum_{l<j}n_ln_j,\qquad C(\Pi)=\sum_{l<j}K_lK_j.
 \label{eq:dimension-measure}
\end{equation}
These are ordering-pair counts in a pairwise formulation. When
\(L\ge2\), the retained dimension fraction is \(C(\Pi)/C_0\).
For \(L=1\), both counts are zero and this ratio is undefined.

\begin{proposition}[Monotonicity of the ordering dimension]
\label{prop:scan-dimension}
For fixed input releases, increasing either \(\delta\) or \(P\),
with the other held fixed, cannot increase any \(K_l\) or \(C(\Pi)\).
\end{proposition}
\begin{proof}
At fixed \(\delta\), split approach \(l\) into maximal runs whose
internal adjacent gaps are at most \(\delta\). If their lengths are
\(m_{l,1},\ldots,m_{l,t_l}\), the scan returns exactly
\begin{equation}
 K_l=\sum_{q=1}^{t_l}\left\lceil\frac{m_{l,q}}{P}\right\rceil.
 \label{eq:scan-run-count}
\end{equation}
Every summand is nonincreasing in \(P\). Increasing \(\delta\)
only merges adjacent runs. For positive run lengths \(a,b\),
\(\lceil(a+b)/P\rceil\le\lceil a/P\rceil+\lceil b/P\rceil\),
so these merges cannot increase \(K_l\). Equation~\eqref{eq:dimension-measure}
then gives the claim for \(C\).
\end{proof}

This dimension property does not imply monotone actual loss or solver
time. With a finite maximum platoon size, changing either limit can move later block
boundaries, so the returned partitions need not be nested and \(G\)
need not be nondecreasing. If the size limit never binds, increasing
\(\delta\) instead gives nested coarsening, for which feasible-set
inclusion does make \(G\) nondecreasing.

\subsection{Offline comparison of uniform settings}
\label{sec:offline-policy-comparison}

\begin{figure}[!htbp]
\centering
\includegraphics[width=\linewidth]{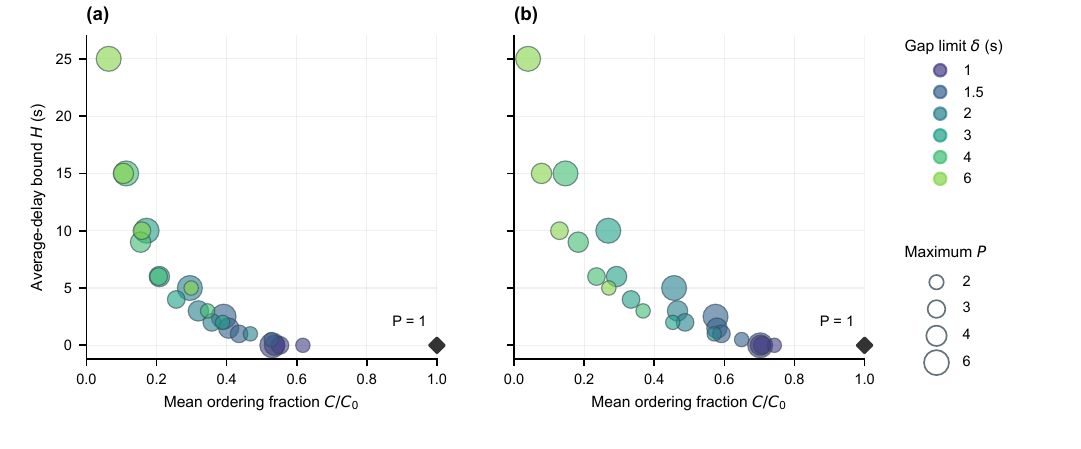}
\caption{Ordering dimension and uniform loss guarantee under
(a) exponential and (b) uniform adjacent release gaps, each with mean
3 s. Horizontal coordinates average \(C/C_0\) over 100 realizations
per family with \(N=100\); vertical coordinates are the uniform
guarantee \(H(\delta,P)\), not observed delay losses. Color denotes
\(\delta\) and bubble area denotes \(P\). The black diamond marks
singleton scheduling. Both panels use common scales and retain every
prescribed setting, including those with zero guaranteed loss.}
\label{fig:chapter4-policy-tradeoff}
\end{figure}

Figure~\ref{fig:chapter4-policy-tradeoff} compares the retained ordering
dimension with the uniform guarantee on a prescribed parameter grid.
Each synthetic instance has four approaches with 25 vehicles each,
so \(N=100\) and \(C_0=3750\). The headways are fixed at
\(\hF=1\) s and \(\hS=2\) s. We generated 100 independent
realizations per arrival family using base seed 20261031. The first
release on each approach is uniform on \([0,3]\) s; subsequent
releases accumulate independent adjacent gaps, either exponential with
mean 3 s or uniform on \([0,6]\) s. Thus the two families have the
same mean adjacent gap. They are synthetic release-time scenarios,
without rounding or a minimum-gap truncation.

Within each family, the same inputs are reused for all 24 settings in
the grid
\[
 \delta\in\{1,1.5,2,3,4,6\}\ \mathrm{s},\qquad
 P\in\{2,3,4,6\}.
\]
The two families use independent seeds.
A separate \(P=1\) baseline has retained fraction one and zero loss.
Each bubble's horizontal coordinate is the mean of \(C/C_0\) over
the 100 inputs; its vertical coordinate is the deterministic \(H\)
of that setting. Color denotes \(\delta\), and bubble area is
proportional to \(P\). No scheduling solution or estimated solver
node count enters these coordinates.

At \(\delta=1\) s and \(P=6\), the mean retained fractions were
0.5303 for exponential gaps and 0.7022 for uniform gaps, corresponding
to reductions of 47.0\% and 29.8\% with zero aggregation loss.
Equal positive guarantees can yield different dimension reductions.
For example, \((\delta,P)=(2\,\mathrm{s},4)\) and
\((4\,\mathrm{s},2)\) both give \(H=3\) s. Their mean retained
fractions were 0.3194 and 0.3458 under exponential gaps, but 0.4664
and 0.3682 under uniform gaps. The ranking therefore reversed between
these samples. This illustrates why restricting the gaps of longer
platoons and allowing larger gaps in shorter platoons need not have
the same dimension effect, even at the same guarantee.

The same setting has exactly the same vertical coordinate in both
panels because the guarantee is independent of the arrival distribution.
Its horizontal coordinate can differ because the frequency and lengths
of threshold runs depend on arrivals. These comparisons inform the
choice of uniform limits without identifying a universally optimal
setting or imposing an optimal frontier on the prescribed grid.

For deployment, sensitivity analysis first examines the lossless
threshold \(\delta=\hF\), then compares larger thresholds and size
maximum platoon sizes against the acceptable delay guarantee and the measured scheduling
cost on representative inputs. The selected pair is fixed before
processing operational batches. Each batch then requires only the scan,
model construction, and downstream scheduling. The present figure
establishes dimension reductions in its stated synthetic scenarios;
Section~\ref{sec:experiments} separately evaluates actual losses and
formation time. Quantifying end-to-end speedup requires paired downstream
solver experiments, with formation, model construction, and solving
reported separately and in total. Offline parameter studies are not
charged as per-batch computation.

The guarantee concerns an optimal reduced schedule. If an equivalent
downstream MILP returns a feasible average delay \(D^{\mathrm{inc}}_\Pi\)
and a valid lower bound \(\underline D_\Pi\le D^*_\Pi\), its
finite-time solution instead satisfies
\begin{align}
 D^{\mathrm{inc}}_\Pi-D^*
 &= (D^{\mathrm{inc}}_\Pi-D^*_\Pi)+G(\Pi)\notag\\
 &\le D^{\mathrm{inc}}_\Pi-\underline D_\Pi+H(\delta,P).
 \label{eq:finite-time-certificate}
\end{align}
The extra term is the absolute optimization residual in average-delay
units. A relative MIP gap cannot be substituted for it. Model equivalence
and a valid solver lower bound are required for this combined certificate.

\FloatBarrier

\section{Static Scheduling Experiments}
\label{sec:experiments}

How much scheduling flexibility does the FIFO scan sacrifice, and how
much solver time does it save? We measure aggregation loss by exact
enumeration on small instances and compare Gurobi schedules on larger
batches with known releases.

\subsection{Common traffic setting and comparison methods}
\label{sec:experiment-design}

Four mutually conflicting FIFO approaches share one conflict resource.
The common static grid has \(N\in\{20,40,60\}\) vehicles, balanced across
approaches, and headways \(\hF=1\) s and \(\hS\in\{2,3\}\) s.
On each approach, the first release is exponential with mean 8 s; every
later same-approach gap is \(1+\operatorname{Exp}(7)\) seconds, where 7 is
the exponential mean. Hence each gap is at least 1 s and the four
long-run rates sum to one vehicle per 2 s. The aggregate process is not
exactly Poisson. All three methods receive identical releases within each
condition. The two \(\hS\) settings at a given \(N\) share releases.

\begin{table}[!htbp]
\centering
\caption{Fixed organizations of the same physical vehicles. Headway-based Platoon and Proposed Platoon use the same release-gap threshold. Only Proposed Platoon limits platoon size.}
\label{tab:fixed-policies}
\small
\begin{tabular}{p{0.28\linewidth}p{0.61\linewidth}}
\toprule
Method & Formation rule \\
\midrule
Non-Platoon & Every vehicle is a separate scheduling unit. \\
Headway-based Platoon & Consecutive same-approach vehicles are joined
when their release gap is at most \(\delta=3\) s, without a size limit. \\
Proposed Platoon & The same FIFO scan and gap limit, with maximum
platoon size \(P=4\). \\
\bottomrule
\end{tabular}
\end{table}

All delays are measured per original vehicle. A platoon is a constrained
passing block, not an online decision variable. The uniform bound for
Proposed Platoon is \(H(3,4)=6\) s per vehicle under either switching
headway. It bounds the difference between optimal values of the restricted
and unrestricted static problems; it does not bound solver or learning error.

\subsubsection{Exact-loss check}
\label{sec:actual-loss}

\begin{figure}[!htbp]
\centering
\includegraphics[width=\linewidth]{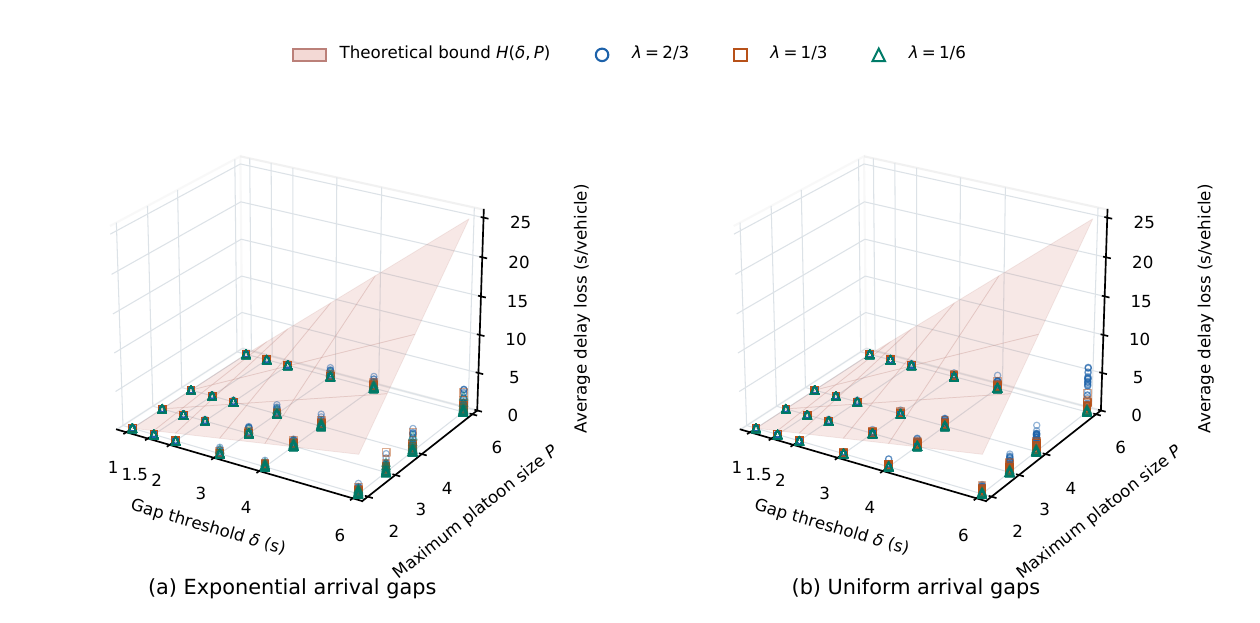}
\caption{Exact aggregation loss and the theoretical upper bound across
release-gap thresholds and maximum platoon sizes. (a) Exponential arrival
gaps. (b) Uniform arrival gaps. Markers show the exact aggregation loss
\(G\) by nominal arrival rate (veh/s). The shaded surface shows the
theoretical upper bound \(H(\delta,P)\), which is the same in both panels.
At each tested combination of \(\delta\) and \(P\), all observed losses
lie on or below the surface. Markers may overlap, especially at zero loss.}
\label{fig:bound-coverage}
\end{figure}

A separate small-instance study enumerated all legal FIFO passing
sequences on 300 inputs and evaluated 24 prespecified \((\delta,P)\)
settings plus a singleton baseline per input. All 7,500 input--policy
evaluations satisfied
\(0\leq G\leq H\); every zero-bound case had zero observed loss.
Positive loss occurred in 1,510 evaluations. Figure~\ref{fig:bound-coverage}
shows how the exact loss and its bound vary across release-gap thresholds
and maximum platoon sizes for the twelve-vehicle inputs. The two panels use different
arrival-gap distributions and share the same theoretical surface. These finite checks test the
implementation; the all-size assertion follows from
Section~\ref{sec:theory}. The exact-loss generator is separate from the
common large static grid and does not estimate its solver or learning
performance.

\subsection{Static scheduling with Gurobi}
\label{sec:math-static}

\subsubsection{Model and comparison}

Gurobi schedules each fixed organization using the same FIFO MILP;
the partition changes the cross-approach ordering dimension while the
objective remains original-vehicle average delay.
\appref{app:scheduling-milp} specifies the formulation. Every
reported feasible schedule was decoded and independently replayed against
the releases and headways. Five paired traffic scenes per
\((N,\hS)\) condition form the final static solver comparison.
At \(N=20,40\), each solve continued to numerical OPTIMAL status
without a time limit. At \(N=60\), the solver-time limit was
10,000 s per method and scene. A TIME\_LIMIT result is a validated
feasible incumbent with a remaining bound gap, not a certified optimum.

\subsubsection{Delay and solver time}
\label{sec:solver-progress}

\begin{table}[!htbp]
\centering
\caption{Gurobi results on five paired scenes per condition. Delay is
the mean validated feasible average delay; time is mean Gurobi solver
time. The \(N=60\) means include time-limited incumbents where indicated.}
\label{tab:shared-static-solver}
\footnotesize
\setlength{\tabcolsep}{4pt}
\begin{tabular}{rrlrrc}
\toprule
\(N\) & \(\hS\) (s) & Method & Delay (s/veh) & Solver time (s) & OPTIMAL/5 \\
\midrule
20 & 2 & Non-Platoon & 0.5979 & 0.038 & 5 \\
20 & 2 & Headway-based Platoon & 0.6437 & 0.020 & 5 \\
20 & 2 & Proposed Platoon & 0.6437 & 0.020 & 5 \\
20 & 3 & Non-Platoon & 1.6173 & 0.210 & 5 \\
20 & 3 & Headway-based Platoon & 1.6321 & 0.108 & 5 \\
20 & 3 & Proposed Platoon & 1.6321 & 0.107 & 5 \\
40 & 2 & Non-Platoon & 1.0640 & 1.036 & 5 \\
40 & 2 & Headway-based Platoon & 1.1191 & 0.261 & 5 \\
40 & 2 & Proposed Platoon & 1.1191 & 0.258 & 5 \\
40 & 3 & Non-Platoon & 2.7477 & 286.292 & 5 \\
40 & 3 & Headway-based Platoon & 2.7585 & 11.553 & 5 \\
40 & 3 & Proposed Platoon & 2.7585 & 11.494 & 5 \\
60 & 2 & Non-Platoon & 1.3643 & 2040.240 & 4 \\
60 & 2 & Headway-based Platoon & 1.4622 & 13.788 & 5 \\
60 & 2 & Proposed Platoon & 1.4622 & 16.860 & 5 \\
60 & 3 & Non-Platoon & 3.2439 & 6322.897 & 2 \\
60 & 3 & Headway-based Platoon & 3.2473 & 1450.427 & 5 \\
60 & 3 & Proposed Platoon & 3.2473 & 1540.102 & 5 \\
\bottomrule
\end{tabular}
\end{table}

At \(N=40,\hS=3\) s, Proposed Platoon reduced mean solver time
by about 96\% relative to Non-Platoon while increasing certified mean
delay by 0.39\%. Across the four \(N=20,40\) conditions its mean
solver time was lower, but Non-Platoon had 0.39--7.11\% lower certified
mean delay. This is the flexibility cost of restricting passing sequences.
At \(N=60\), all platoon runs reached OPTIMAL status within the limit,
whereas four Non-Platoon runs did not. Its recorded feasible means are
lower than the platoon means, but the unresolved Non-Platoon optima and
their exact loss remain unknown. Headway-based Platoon and Proposed
Platoon returned identical delay on all 30 paired tasks. The size limit
changed one \(N=60\) partition for each \(\hS\) setting but gave no
observed delay advantage in this sample.

\begin{figure}[!htbp]
\centering
\includegraphics[width=\linewidth]{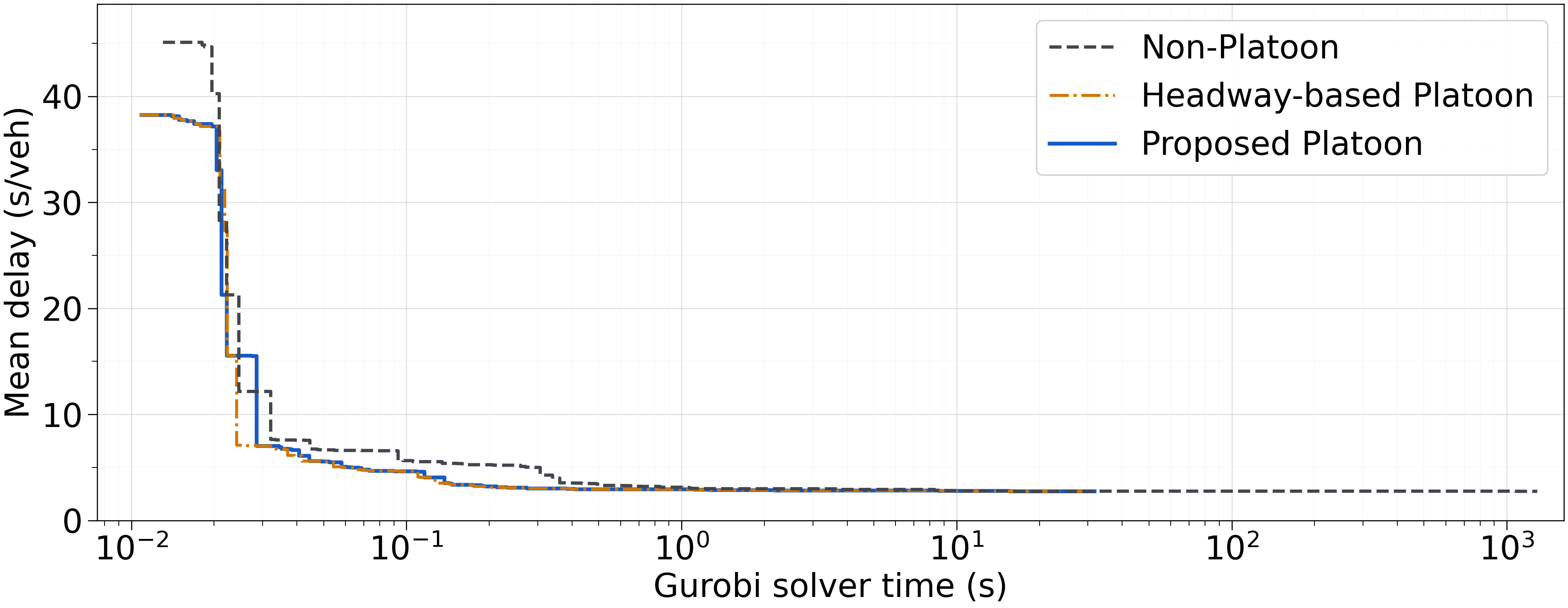}
\caption{Five-scene mean incumbent delay at \(N=40,\hS=3\) s.
The solver-time axis is logarithmic and the delay axis is linear.
Curves end when the last scene for that method terminates.}
\label{fig:solver-progress}
\end{figure}

\begin{figure}[!htbp]
\centering
\includegraphics[width=\linewidth]{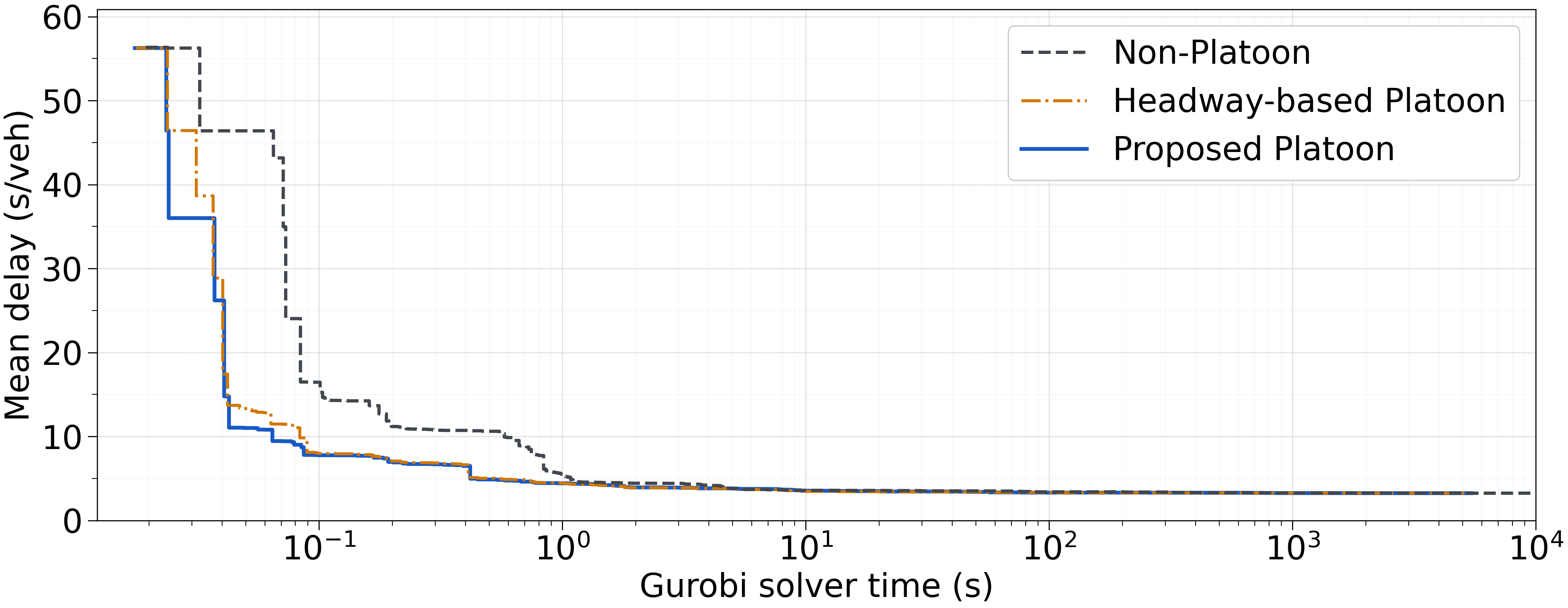}
\caption{The same comparison at \(N=60,\hS=3\) s. Non-Platoon
has only two OPTIMAL runs by the 10,000 s limit; both platoon methods
have five.}
\label{fig:solver-progress-large}
\end{figure}

Figures~\ref{fig:solver-progress} and~\ref{fig:solver-progress-large}
show how validated incumbents improved before terminal status. Each
line is a five-scene mean after all five have a feasible incumbent.
An early finishing scene retains its terminal incumbent only until
the last scene for that method finishes; the curve then ends. The
horizontal axis is solver time, excluding formation, model construction,
and final validation. Section~\ref{sec:rolling} measures
delivery under a common deadline.

\subsubsection{Finite-time interpretation and scope}
\label{sec:common-budget}

For any validated incumbent \(U_\Pi\) and usable lower bound
\(L_\Pi\) of the same restricted model, both in seconds per
original vehicle,
\begin{equation}
U_\Pi-D^* \leq H(\delta,P)+(U_\Pi-L_\Pi).
\label{eq:experimental-certificates}
\end{equation}
The two terms represent fixed aggregation and incomplete optimization.
An incumbent without a usable lower bound cannot receive this numerical
certificate. The deadlines in Section~\ref{sec:rolling}
apply only to rolling schedules. Preprocessing,
model construction, decoding, and validation must be timed separately
and included in operational response time. Five scenes per condition
support descriptive paired comparisons, not a population guarantee.
All six completed curves and per-scene bounds remain in the experiment
record.
\FloatBarrier

\section{Rolling Scheduling with Advance Observation}
\label{sec:rolling}

A vehicle detected upstream can influence the next passing order
before it can enter the conflict area. Seeing it sooner gives the
controller more options, but also more vehicles to schedule before
the deadline. We ask when grouping these vehicles sacrifices scheduling
flexibility and whether it reduces the waiting experienced over five
minutes of continuous traffic.

\subsection{Observation, scheduling and execution}
\label{sec:rolling-mechanism}

Four FIFO approaches share one conflict area with \(\hF=1\) s and
\(\hS=3\) s. Combined demand is 0.5, \(2/3\) or 0.8 vehicles/s.
Vehicle \(i\) can first enter at its release \(r_i\). An upstream
detector reveals this time exactly at \(o_i=r_i-\tau\), where
\(\tau\in\{0,10,20\}\) s is a common observation lead. These scenarios
represent detection at the conflict area and two choices of upstream
travel time. They assume perfect information about detected vehicles.
Every 5 s, starting at \(t=0\), the controller considers all uncommitted
vehicles with \(o_i\le t\), including any already detected at time zero.
Vehicles detected during computation wait for the next update.

We use the three fixed rules in Table~\ref{tab:fixed-policies}.
Both platoon rules scan the \emph{original} release gaps with
\(\delta=3\) s. Only the Proposed Platoon rule limits a platoon to four vehicles.
All methods activate the plan at \(x=t+B\), even when ready earlier,
where \(B\) is 5, 20, 100 or 1,000 ms. If the last committed vehicle
is from approach \(a\) and passes at \(c\), define
\begin{equation}
 b_\ell=\max\{x,c+h_{a\ell}\},\qquad
 \tilde r_i=\max\{r_i,b_\ell\},\quad i\text{ on approach }\ell ,
 \label{eq:rolling-floor}
\end{equation}
where \(h_{a\ell}=\hF\) for \(a=\ell\) and \(\hS\) otherwise.
With no prior commitment, \(b_\ell=x\). The scheduling MILP uses
\(\tilde r_i\). The first vehicle respects the committed boundary,
and every subsequent vehicle follows its actual predecessor. After
the first vehicle, the service floors cannot add a further restriction
because they differ by at most \(\hS-\hF\) across approaches and a
switch takes \(\hS\). Subtracting original instead of effective releases
adds a common constant to the delay of every schedule of this batch.

The controller commits each block whose first vehicle passes before
the next activation, including any members passing later. It reconsiders
the remaining blocks at the next update. If no complete plan passes
validation by the deadline, vehicles in the visible batch are served
as singletons in release order, breaking ties by approach, subject to
the same commitment rule and headways.

\subsection{Why detection at release is a lossless control}

For \(\tau=0\), every visible vehicle satisfies \(r_i\le t\le x\).
Thus \(\tilde r_i=b_\ell\) throughout approach \(\ell\).
Apply Lemma~\ref{lem:zero-loss} to the partition with one block per
nonempty approach. Every vehicle-level optimum serves each approach
consecutively, so all three rules have \emph{the same optimal vehicle
orders} for a fixed state. The rules can still give different MILP sizes.

This case admits a simple exact reference. Let \(n_\ell\) count the
visible uncommitted vehicles on approach \(\ell\), \(N=\sum_\ell n_\ell\),
and let \(\pi\) order the \(L_t\) nonempty approaches. After the first
passage there is no waiting for releases. Summing passing times gives
\begin{equation}
 F(\pi)=N b_{\pi_1}+\frac{N(N-1)}{2}\hF
       +(\hS-\hF)\sum_{j=1}^{L_t}(j-1)n_{\pi_j}.
 \label{eq:rolling-exact}
\end{equation}
Each switch adds \(\hS-\hF\) to every remaining passage. Exchanging
inverted adjacent queue lengths minimizes the last term by ordering queues
from longest to shortest. Only approach \(a\) can have a smaller
first-passage floor. It therefore suffices to compare the length order
with the order placing \(a\) first and sorting the rest by length,
when \(a\) is present. We resolve ties by lexicographic approach order.

Whole-block commitments can differ across rules. Suppose a block
continues across an activation \(x\), with its last passage before
\(x\) at \(c\) on approach \(a\). The next member is due at
\(c+\hF\ge x\). A controller free to reconsider that member must
also continue on \(a\). Moving \(a\) to the front saves
\(N(\hS-\hF)\) in the first term of Eq.~\eqref{eq:rolling-exact}
if another approach was first. The increase in the last term is
at most \((N-n_a)(\hS-\hF)\), strictly smaller. This argument also
applies after any longer committed portion of the same block.
All controllers therefore finish the same visible queue on \(a\)
before switching, then face the same remaining queues. Induction
over activations gives identical passages for exact decisions with
the common tie rule and no fallback. This is a per-update optimum,
without knowledge of later arrivals.

For \(\tau>B\), a detected vehicle may have \(r_i>x\). On the same
approach the effective gaps are at most \((\tau-B)_+\), since
\(r_i\le t+\tau\) and \(b_\ell\ge t+B\). Leads up to \(B+\hF\)
therefore remain lossless at a fixed update. Longer leads can allow
another approach to use an interval between platoon members.
The floor in Eq.~\eqref{eq:rolling-floor} can only shrink same-approach
gaps, so Theorem~\ref{thm:policy-bound} applies to the partition formed by Proposed Platoon on this effective batch. It does not bound waiting across
changing commitments and incomplete solves.

\subsection{Evaluation and reproducibility}
\label{sec:rolling-evaluation}

For the \(N(T)\) vehicles released by \(T=300\) s we measure
\[
 W(T)=\frac{1}{N(T)}\sum_{i:r_i\le T}
 \bigl(\min\{C_i,T\}-r_i\bigr).
\]
An unserved vehicle contributes \(T-r_i\). Early detection adds no
waiting before release. The queue counts released vehicles that have
yet to pass, including those already committed. We average each
measure equally over eight streams per condition and pool nonempty
updates to compute fallback percentages.

On each approach the first release is exponential with mean
\(m\in\{8,6,5\}\) s. Each subsequent gap is \(1+\operatorname{Exp}(m-1)\) s,
where the parameter is the exponential mean. We retain the 24 original
streams (seeds 62001--62008 at each rate) through 300 s and extend
them to 320 s so detection continues near the cutoff. All 864 new
runs share these inputs across three leads, four deadlines and three
rules. We repeat the zero-lead condition alongside the new cases and
report the original 288 runs separately in \appref{app:rolling-detail}.

The delivery clock covers grouping, model construction, optimization,
expansion and validation from receipt of the visible batch. At each
incumbent and at termination we check coverage, FIFO, block continuity
and headways, then replay from the committed boundary. We retain the
lowest-delay plan validated on time, keeping the first in a tie.
A later improvement cannot change execution. We simulate activation
from these timestamps, excluding communication and actuation.
We use 24 workers on separate logical CPUs of an AMD Ryzen Threadripper
PRO 7985WX, each with a warmed single-threaded Gurobi 13.0.2 environment.
We randomize method order on one worker per stream, lead and deadline.
Different leads use different workers, so comparisons across leads
can also reflect processor load. We reserve 1~ms for
decoding. Independent replay checks detected vehicles, full plans
and commitments, and recovers \(W(T)\) from the area under the queue.

\subsection{Aggregation loss on a common batch}
\label{sec:rolling-math}

To isolate the effect of grouping, we hold the committed prefix fixed
at each update of the original 20 ms Non-Platoon runs from 0 to
275 s and vary only the observation lead and partition. For each lead,
we compare the three optima on exactly the same pending vehicles.
Across 1,344 snapshots per lead, the fraction of adjacent same-approach
pairs with an effective gap above 1 s was 0, 26.9 and 46.2\% at leads
of 0, 10 and 20 s, respectively.

We compute exact optima for 2--20 vehicles by enumeration in \appref{app:rolling-detail}. Proposed Platoon increased
optimal delay in 0 of 967, 25 of 849 and 31 of 564 batches, respectively.
Its mean loss, including zeros, was 0, 0.009 and 0.011 s per vehicle.
Headway-based Platoon incurred positive loss in 0, 27 and 31 batches.
Proposed Platoon strictly reduced loss relative to Headway-based Platoon in three batches, all at a 10 s lead.
In one 20-vehicle batch it split six vehicles into blocks of four and
two, reducing the loss from 0.400 to 0.254 s per vehicle.
These overlapping snapshots have different size distributions.
Only ten high-demand batches qualified at a 20 s lead, so the sample
cannot establish how loss varies with observation lead.

\subsection{Waiting under delivery deadlines}
\label{sec:window}
\newcommand{\originalcontrol}{%
0.50 & 5 & 7.63 & 8.36 & 7.88 & 7.83 & 0.4 & 0.0 & 0.0 \\
 & 20 & 7.64 & 7.67 & 7.64 & 7.64 & 0.0 & 0.0 & 0.0 \\
 & 100 & 7.72 & 7.68 & 7.71 & 7.71 & 0.0 & 0.0 & 0.0 \\
 & 1000 & 8.60 & 8.56 & 8.59 & 8.59 & 0.0 & 0.0 & 0.0 \\
\midrule
0.67 & 5 & 11.22 & 32.70 & 15.86 & 16.14 & 35.4 & 8.3 & 4.9 \\
 & 20 & 11.24 & 15.65 & 12.34 & 12.47 & 3.2 & 0.0 & 0.0 \\
 & 100 & 11.31 & 11.90 & 11.55 & 11.56 & 0.0 & 0.0 & 0.0 \\
 & 1000 & 12.17 & 12.29 & 12.40 & 12.40 & 0.0 & 0.0 & 0.0 \\
\midrule
0.80 & 5 & 16.72 & 74.33 & 51.76 & 48.29 & 84.5 & 60.6 & 55.3 \\
 & 20 & 16.73 & 42.79 & 23.29 & 22.64 & 41.5 & 0.0 & 0.0 \\
 & 100 & 16.81 & 25.64 & 18.25 & 17.84 & 0.0 & 0.0 & 0.0 \\
 & 1000 & 17.65 & 20.49 & 17.93 & 17.95 & 0.0 & 0.0 & 0.0 \\%
}
\newcommand{\previewheavy}{%
0 & 5 & 76.79 & 61.84 & 58.11 & 87.5 & 73.5 & 67.4 & 8 \\
 & 20 & 49.99 & 26.95 & 26.23 & 53.4 & 10.4 & 6.8 & 8 \\
 & 100 & 27.99 & 18.10 & 18.43 & 0.6 & 0.0 & 0.0 & 8 \\
 & 1000 & 20.55 & 17.94 & 17.93 & 0.0 & 0.0 & 0.0 & 6 \\
\midrule
10 & 5 & 83.04 & 75.62 & 76.31 & 94.6 & 87.3 & 88.5 & 8 \\
 & 20 & 73.28 & 44.30 & 43.29 & 75.8 & 34.6 & 40.8 & 8 \\
 & 100 & 61.62 & 22.32 & 26.53 & 41.5 & 0.0 & 0.0 & 8 \\
 & 1000 & 26.70 & 14.93 & 15.29 & 0.8 & 0.0 & 0.0 & 8 \\
\midrule
20 & 5 & 86.29 & 84.99 & 86.12 & 99.6 & 96.5 & 97.1 & 3 \\
 & 20 & 83.88 & 70.37 & 72.28 & 91.7 & 68.8 & 71.2 & 8 \\
 & 100 & 83.89 & 51.41 & 55.81 & 63.3 & 13.3 & 17.5 & 7 \\
 & 1000 & 40.94 & 17.39 & 18.29 & 11.5 & 0.0 & 0.0 & 8 \\%
}
\newcommand{\previewlower}{%
0.50 & 0 & 5 & 8.39 & 8.10 & 8.49 & 1.3 & 0.0 & 0.4 \\
 &  & 20 & 7.63 & 7.61 & 7.64 & 0.0 & 0.0 & 0.0 \\
 &  & 100 & 7.68 & 7.71 & 7.71 & 0.0 & 0.0 & 0.0 \\
 &  & 1000 & 8.56 & 8.59 & 8.59 & 0.0 & 0.0 & 0.0 \\
\midrule
 & 10 & 5 & 25.06 & 11.19 & 10.68 & 44.0 & 12.1 & 11.9 \\
 &  & 20 & 6.50 & 4.64 & 4.92 & 0.4 & 0.0 & 0.0 \\
 &  & 100 & 4.51 & 4.53 & 4.51 & 0.0 & 0.0 & 0.0 \\
 &  & 1000 & 4.46 & 4.52 & 4.52 & 0.0 & 0.0 & 0.0 \\
\midrule
 & 20 & 5 & 39.70 & 31.02 & 32.72 & 83.3 & 64.8 & 64.6 \\
 &  & 20 & 14.00 & 5.61 & 5.31 & 15.2 & 0.0 & 0.0 \\
 &  & 100 & 6.83 & 4.63 & 4.65 & 0.0 & 0.0 & 0.0 \\
 &  & 1000 & 4.50 & 4.34 & 4.34 & 0.0 & 0.0 & 0.0 \\
\midrule
0.67 & 0 & 5 & 47.38 & 24.47 & 33.56 & 65.7 & 28.8 & 34.5 \\
 &  & 20 & 13.31 & 12.35 & 12.20 & 0.0 & 0.0 & 0.0 \\
 &  & 100 & 11.63 & 11.55 & 11.56 & 0.0 & 0.0 & 0.0 \\
 &  & 1000 & 12.30 & 12.40 & 12.40 & 0.0 & 0.0 & 0.0 \\
\midrule
 & 10 & 5 & 65.60 & 51.74 & 54.63 & 89.4 & 70.6 & 74.8 \\
 &  & 20 & 41.44 & 11.91 & 13.43 & 43.1 & 0.0 & 0.6 \\
 &  & 100 & 16.51 & 9.39 & 8.51 & 0.4 & 0.0 & 0.0 \\
 &  & 1000 & 8.62 & 8.27 & 8.37 & 0.0 & 0.0 & 0.0 \\
\midrule
 & 20 & 5 & 68.19 & 66.76 & 64.99 & 95.6 & 90.4 & 89.6 \\
 &  & 20 & 60.18 & 40.68 & 41.03 & 76.5 & 39.6 & 40.2 \\
 &  & 100 & 52.23 & 12.90 & 23.07 & 31.0 & 0.0 & 0.8 \\
 &  & 1000 & 9.83 & 8.13 & 8.09 & 0.0 & 0.0 & 0.0 \\%
}
\newcommand{\previewtiming}{%
0 & NP & 23.6 & 23.6 & 0.08 & 8.85 & 79.91 & 1.01 & 89.07 \\
 & HP & 15.0 & 9.9 & 0.06 & 1.82 & 59.54 & 0.91 & 61.58 \\
 & PP & 15.3 & 10.1 & 0.06 & 2.00 & 59.51 & 0.93 & 61.74 \\
\midrule
10 & NP & 57.5 & 57.5 & 0.13 & 66.99 & 50.28 & 0.63 & 117.65 \\
 & HP & 25.9 & 16.4 & 0.07 & 5.31 & 86.34 & 1.19 & 92.00 \\
 & PP & 29.3 & 18.4 & 0.08 & 6.68 & 85.45 & 1.26 & 92.52 \\
\midrule
20 & NP & 83.7 & 83.7 & 0.15 & 119.65 & 31.19 & 0.42 & 151.15 \\
 & HP & 57.5 & 35.5 & 0.11 & 23.24 & 77.16 & 1.51 & 100.91 \\
 & PP & 61.3 & 38.3 & 0.12 & 28.43 & 72.61 & 1.48 & 101.62 \\%
}

\begin{figure}[!htbp]
\centering
\includegraphics[width=\linewidth]{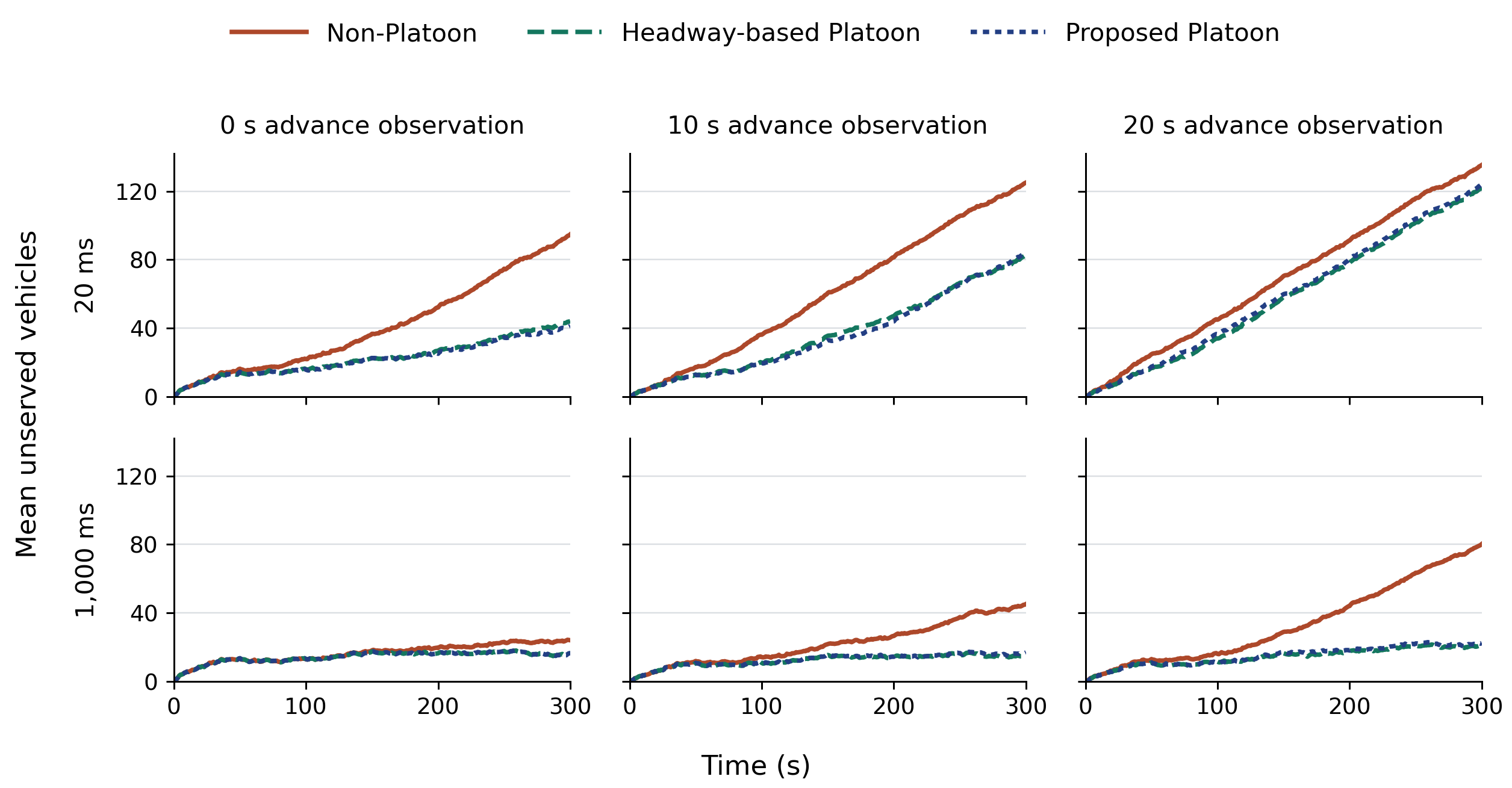}
\caption{Released vehicles still waiting at 0.8 vehicles/s, averaged
over eight streams. The rows compare delivery budgets and the
columns compare observation leads on a common vertical scale.}
\label{fig:window}
\end{figure}

With a 10 s observation lead and 20 ms to deliver a plan at
0.8 vehicles/s, Proposed Platoon reduced mean waiting from 73.28 to
43.29 s per arrival relative to the Non-Platoon MILP, a reduction
of 40.9\% (Table~\ref{tab:window}). Waiting fell on all eight
streams. Fallback occurred on 196 of 480 updates with Proposed Platoon and
364 of 480 with Non-Platoon. At a 20 s lead the reduction narrowed
to 13.8\%, and even Proposed Platoon required fallback on 342 of
480 updates. Substantial queues remained at the cutoff
(Figure~\ref{fig:window}).

\begin{table}[!htbp]
\centering
\caption{Five-minute simulations at 0.8 vehicles/s in the new runs.
NP denotes Non-Platoon, HP denotes Headway-based Platoon, and PP denotes
Proposed Platoon.
Waiting is the mean over eight streams. Fallback is the percentage
of nonempty updates without a timely validated plan. Wins count
streams where Proposed Platoon had lower waiting than Non-Platoon.}
\label{tab:window}
\small
\begin{tabular}{rrrrrrrrr}
\toprule
& & \multicolumn{3}{c}{\(W(300)\) (s/arrival)} &
\multicolumn{3}{c}{Fallback (\%)} & \\
\cmidrule(lr){3-5}\cmidrule(lr){6-8}
\(\tau\) (s) & \(B\) (ms) & NP & HP & PP & NP & HP & PP & Wins\\
\midrule
\previewheavy
\bottomrule
\end{tabular}
\end{table}

At high demand and 20 ms, Proposed Platoon incurred 26.23, 43.29 and
72.28 s per arrival as the lead increased from 0 to 10 and 20 s.
With 1,000 ms, its waiting fell from 17.93 to 15.29 s at a 10 s
lead before rising to 18.29 s at 20 s. At 0.5 vehicles/s and
1,000 ms, all three rules recorded lower waiting at a 10 s lead than at zero, but
Non-Platoon yielded 4.46 s per arrival compared with
4.52 s for both platoon rules (\appref{app:rolling-detail}).

At high demand with a 100 ms budget, mean model construction times at
10 and 20 s of advance observation were 66.99 and 119.65 ms at
Non-Platoon and 6.68 and 28.43 ms with Proposed Platoon
(\appref{app:rolling-detail}). Each controller's workload includes
its own backlog as well as newly detected vehicles.

Across the 24 combinations with advance observation, Proposed Platoon
had lower mean waiting than Non-Platoon in 22 cases.
Compared with Headway-based Platoon, Proposed Platoon had lower waiting in seven,
higher waiting in 16 and the same waiting in one, using unrounded
means. At intermediate demand with a 20 s lead and 100 ms budget,
Proposed Platoon increased mean waiting relative to Headway-based Platoon from 12.90 to 23.07 s per arrival.
Delivered plans, tie choices and evolving queues all affect waiting,
even in the lossless control. These five-minute comparisons measure
neither optimal aggregation loss nor long-run stability.
\FloatBarrier

\clearpage
\section{Inference Time and Delay in Reinforcement Learning}
\label{sec:learning-static}

Can grouping vehicles also shorten the time a learned policy takes to
construct a schedule? We return to the six static conditions in
Section~\ref{sec:experiment-design}, where all releases are known.
A policy trained by proximal policy optimization (PPO) selects a
nonempty approach at each step. One selection schedules either the
next vehicle or the entire next platoon. Grouping therefore reduces
the number of policy evaluations whenever a block contains multiple
vehicles.

We trained one policy per formation rule using the same network
architecture and a reward based on the negative increment in mean
vehicle delay. Training used one seed and stopped before any policy
met the joint quality and stability criterion. We evaluated the frozen
policies on the same 64 validation scenes per condition, choosing the
highest-probability feasible action at each step. These results describe
validation performance.

\begin{table}[!htbp]
\centering
\caption{Static PPO validation. Delay averages the six conditions
equally. Inference includes formation, policy decisions and schedule
execution in the simulator. It excludes model loading and independent
replay. We take the median of three runs per scene, then the median
across scenes for each condition and average over the two switching
headways.}
\label{tab:learning-paused}
\small
\begin{tabular}{lrrrr}
\toprule
 & \multicolumn{3}{c}{Inference time (ms)} & Mean delay \\
\cmidrule(lr){2-4}
Formation & \(N=20\) & \(N=40\) & \(N=60\) & (s/vehicle)\\
\midrule
Non-Platoon & 5.18 & 10.42 & 15.74 & 2.218\\
Headway-based Platoon & 4.15 & 7.93 & 12.27 & 2.335\\
Proposed Platoon & 4.16 & 7.92 & 12.29 & 2.345\\
\bottomrule
\end{tabular}
\end{table}

Proposed Platoon reduced inference time by approximately 20--24\%
across the three batch sizes (Table~\ref{tab:learning-paused}).
For 60 vehicles, the policy made 46.5 decisions on average instead
of 60, saving 3.45 ms per schedule. Headway-based Platoon achieved similar
times. The speed gain came with 5.7\% higher mean validation delay
for Proposed Platoon than for Non-Platoon.

When the arrival rate fell to one-quarter and one-eighth of the
training rate, Proposed Platoon had the lowest mean delay among the
three frozen policies at both rates. Even so, it incurred 0.498 and
6.969 s per vehicle, respectively, compared with 0.326 and 0.147 s
under first-come-first-served scheduling with the same partition.
The observed computational benefit is specific to inference. Training
efficiency and performance under rolling arrivals remain open questions.
\FloatBarrier

\section{Conclusion}
\label{sec:conclusion}

For a single shared conflict resource with FIFO approaches, limiting
internal release gaps to \(\delta\) and platoon size to \(P\) bounds
optimal average-delay loss by
\(H(\delta,P)=(P-1)\pospart{\delta-\hF}\). The guarantee depends on
strategy parameters rather than realized arrivals or vehicle count.
The bound is sharp near the largest uniform zero-loss threshold
\(\hF\) for \(P\ge2\). Above this threshold, Headway-based Platoon allows unbounded loss even with two approaches.
At any fixed \(\delta>\hF\), the ratio of the worst-case loss over
all finite systems to \(H\) tends to one as \(P\) grows. A single
FIFO scan enforces both limits without online partition optimization.

On the common static traffic grid, the fixed platoon organizations
reduced Gurobi solver time, especially in the harder 40- and
60-vehicle conditions. Where all methods reached numerical optimality,
Non-Platoon retained slightly lower mean delay. Headway-based Platoon and Proposed Platoon
had identical delay in the paired final solver scenes, so this sample
does not establish an added quality benefit from the size limit.

When vehicles first become visible at release, grouping an entire
approach preserves every optimal order at a given update. Advance
observation restores the possibility of losing flexibility. At
0.8 vehicles/s with a 20 ms deadline, Proposed Platoon reduced
five-minute waiting per arrival relative to the vehicle-level
Gurobi model by 40.9\% with 10 s of advance observation and by
13.8\% with 20 s. All three controllers recorded more waiting at
the longer lead in this condition. Headway-based Platoon yielded
lower mean waiting than Proposed Platoon in 16 of the 24 settings
with advance observation. The size limit provides a uniform static guarantee
but showed no consistent advantage in these rolling comparisons.

In the separate static PPO study, Proposed Platoon reduced inference
time by 20--24\% but increased mean validation delay by 5.7\%.
None of the policies met the convergence criterion before training
stopped, and all transferred poorly to sparse arrivals. The static
bound covers optimal aggregation loss. Extending it to rolling
commitments or assessing learned policies across windows requires
separate analysis.

\section*{CRediT authorship contribution statement}
\noindent
\textbf{Keke Long} --- Investigation, Methodology, Writing -- original draft.\\
\textbf{Hang Zhou} --- Writing -- review \& editing.\\
\textbf{Shixiao Liang} --- Writing -- review \& editing.\\
\textbf{Xiaopeng Li} --- Conceptualization, Supervision.

\appendix
\section{Equivalent downstream scheduling formulation}
\label{app:scheduling-milp}

For a fixed contiguous partition \(\Pi\), the following mixed-integer
linear formulation has optimal total delay \(ND^*_\Pi\). Singleton
partitions give the vehicle-level comparator. Let \(f(p)\) and \(t(p)\)
denote the first and last vehicles of platoon \(p\). To accommodate any
finite time origin, define
\begin{equation}
 \begin{gathered}
 a=\min_v r_v,\qquad \rho_v=r_v-a,\qquad R=\max_v\rho_v,\\
 T=R+(N-1)\hS,\qquad M=T+\hS.
 \end{gathered}
 \label{eq:milp-horizon}
\end{equation}
The variable \(x_v\in[0,T]\) is the shifted passing time of vehicle
\(v\); its original passing time is \(a+x_v\). Let \(\mathcal Q\)
contain one arbitrarily oriented representative \((p,q)\) of each
cross-approach platoon pair. Binary \(y_{pq}\) equals one when \(p\)
precedes \(q\). The formulation is
\begin{align}
 \min\quad &\sum_{v\in\vehicles}(x_v-\rho_v)
 \label{eq:milp-objective}\\
 \text{subject to}\quad
 &x_v\ge\rho_v &&(v\in\vehicles),
 \label{eq:milp-release}\\
 &x_{l,i+1}\ge x_{l,i}+\hF
 &&(l\in\approaches,\ 1\le i<n_l),
 \label{eq:milp-fifo}\\
 &x_{f(q)}\ge x_{t(p)}+\hS-M(1-y_{pq})
 &&((p,q)\in\mathcal Q),
 \label{eq:milp-order-forward}\\
 &x_{f(p)}\ge x_{t(q)}+\hS-My_{pq}
 &&((p,q)\in\mathcal Q),
 \label{eq:milp-order-reverse}\\
 &0\le x_v\le T &&(v\in\vehicles),\notag\\
 &y_{pq}\in\{0,1\} &&((p,q)\in\mathcal Q).\notag
\end{align}
Equation~\eqref{eq:milp-fifo} applies within and between successive
platoons on every approach. It permits internal waiting when releases
require more than \(\hF\); it does not fix internal passing headways.
With explicit release rows, the model contains \(N\) continuous
variables, \(C(\Pi)\) binary variables, and \(2N-L+2C(\Pi)\) linear
constraints, excluding variable bounds.

\begin{proposition}[Equivalence to the sequence model]
\label{prop:milp-equivalence}
Under the assumptions of Section~\ref{sec:formulation}, the minimum of
Eqs.~\eqref{eq:milp-objective}--\eqref{eq:milp-order-reverse}, with the
stated variable domains, equals \(ND^*_\Pi\).
\end{proposition}
\begin{proof}
For any admissible sequence, the earliest shifted passing time of its
\(k\)-th vehicle is at most \(R+(k-1)\hS\), by induction in the
maximum recursion. All such times therefore lie in \([0,T]\).
An inactive disjunction has right-hand side at most
\(T+\hS-M=0\), so it is redundant throughout this box.

Take a FIFO sequence respecting \(\Pi\), assign its earliest shifted
passing times to \(x\), and choose each binary according to its
platoon order. Release inequalities hold by construction. A path
between immediate FIFO successors has total separation at least
\(\hF\). A path from the last vehicle of an earlier platoon to the
first vehicle of a later platoon on another approach contains at least
one switch, and hence separation at least \(\hS\). Thus the FIFO
and active cross-approach inequalities hold even for platoons that
are not adjacent in the complete sequence. The objective equals its
original total delay because \(x_v-\rho_v=(a+x_v)-r_v\).

Conversely, take a feasible integer solution. The interval
\([x_{f(p)},x_{t(p)}]\) contains the passing times of platoon \(p\).
Different-approach intervals are separated in one direction by the
active disjunction. Same-approach intervals are separated in FIFO
order by Eq.~\eqref{eq:milp-fifo}. All intervals are therefore
pairwise disjoint with positive separation. Sorting their first
passing times yields a total platoon order preserving FIFO; expanding
each platoon produces a sequence in \(\pseqset\). Its adjacent
vehicles satisfy their required separations at the MILP times.
Applying the earliest-time recursion to this sequence can only
decrease passing times, by induction, so its total delay is no
larger than the MILP objective. These two constructions give both
optimal-value inequalities and establish equality. They also establish
feasibility and boundedness for every allowed instance.
\end{proof}

The time box retains the earliest schedule of every admissible order;
it need not retain unnecessarily delayed versions of those schedules.
No separate transitivity constraints are required, because any
directed precedence cycle would strictly increase passing time around
the cycle. The time shift is necessary when releases may be negative:
an unshifted nonnegative passing-time domain would change the model.

For a finite-time incumbent, the platoon order is decoded and its
passing times and total delay are recomputed using
Eqs.~\eqref{eq:first-completion}--\eqref{eq:completion-recursion}.
Coverage, FIFO order, and platoon continuity are checked before the
result is reported. Both the objective and a valid solver lower bound
are divided by \(N\) before using Eq.~\eqref{eq:finite-time-certificate}.
Floating-point termination and feasibility tolerances are reported
separately from the exact analytical equivalence proved here.

\section{Exact verification domains}
\label{app:exact-verification}

\begin{table}[!htbp]
\centering
\caption{Completed exact verification. Each row is a separate check domain;
settings within an input are paired observations. All tested comparisons passed.}
\label{tab:verification-summary}
\small
\begin{tabular}{p{0.43\linewidth}rrl}
\toprule
Check & Inputs & Settings & Arithmetic \\
\midrule
Uniform-bound comparison chain & 2,614 & 47,052 & Integer \\
Arbitrary admissible partitions & 1,482 & 53,403 & Rational \\
FIFO scan and dimension properties & 248 & 5,210 & Rational \\
New actual-loss experiment & 300 & 7,500 & Integer \\
\bottomrule
\end{tabular}
\end{table}

The main verifier enumerated every FIFO sequence for each tested instance
and every sequence satisfying each partition returned by the scan.
It compared optimal total passing times on both the original releases
and the auxiliary releases in Eq.~\eqref{eq:backward-release-closure}.
An independent recursion was cross-checked against the existing exact
delay evaluator. All comparisons used exact integer arithmetic.

The exhaustive domain used queue counts
\((2,1)\), \((2,2)\), \((3,1)\), and \((2,1,1)\), with every
nondecreasing release vector taking entries from \(\{0,1,2,3,4\}\).
The headway pairs \((\hF,\hS)\) were \((1,2)\), \((1,4)\), and \((2,3)\).
For each instance it evaluated
\(\delta\in\{0,1,2,3,4,6\}\) and \(P\in\{1,2,3\}\).
An additional 64 instances used seed 20261031, counts drawn cyclically
from \((3,3,2)\), \((4,2)\), and \((2,2,2)\), the same headway pairs, and sorted
integer releases from 0 through 24.

Across 2,550 exhaustive and 64 seeded instances, all 47,052
instance--setting pairs satisfied \(0\le G\le H\). The checks covered
6,536 distinct instance--partition transformations, including unchanged
FIFO across platoon boundaries, the per-vehicle release-shift limit,
losslessness of the fixed partition on the auxiliary instance, and the
complete objective comparison in Eq.~\eqref{eq:uniform-comparison-chain}.
There were 1,326 positive-loss cases. The largest observed \(G/H\) for
\(H>0\) was \(1/2\); this is a sample maximum, not an upper bound on
the worst-case ratio. Proposition~\ref{prop:policy-sharpness} explains
why larger systems can approach one.

A separate rational-arithmetic check covered 1,482 instances and all
their contiguous partitions, with release values \(\{-1,0,1/2,2\}\).
Its nine queue-count patterns had up to four vehicles and three approaches;
headway pairs were \((1/2,3/2),(1,2),(3/2,7/4)\).
It checked 53,403 admissible partition--setting combinations, including
22,854 combinations whose partition was not returned by the scan at that
setting. This exercises the theorem's broader partition scope and its
\(L=1\), \(N=1\), \(P>N\), negative-release and equal-release cases.
It also checked 3,388 lossless-link exchanges, bounded perturbations on
126,027 sequence--perturbation pairs, and 48 parameter choices in the
sharpness construction, including its boundary and \(m=1\).
All checks passed in these specified domains.

The formation properties in Section~\ref{sec:uniform-fifo-scan} were
also checked independently on 248 rational-release instances and 5,210
instance--setting pairs. A run-length construction reproduced the scan's
complete partitions and ordering dimensions. The checks covered threshold
equality, singleton limits, size limits larger than the batch, and negative or
equal releases. They included 4,224 comparisons as \(\delta\) increased,
3,900 as \(P\) increased, and 1,062 comparisons of nested partitions
and optimal losses when the size limit did not bind. All passed in the tested
domain; the propositions supply the general statements.

For the construction in \appref{app:cap-growth}, we enumerated
50,638 FIFO sequences and 1,414 grouped sequences across 98 cases
with two to four approaches, counting identical partitions once per
case. We checked the grouped optimum in Eq.~\eqref{eq:cap-profile}
and the loss inequality in Eq.~\eqref{eq:cap-witness}. In 756 additional
cases we replayed the two constructed schedules and checked their
passing times by both recursion and prefix maximization. These
additional checks did not compute unrestricted optima.

\subsection{Retained formation-time measurements}

A separate scan-only timing study used eight renewal inputs at each of
three sizes: \(N=100\), \(1000\), and \(10000\). All inputs had four
balanced queues, \(\delta=3\) s, and \(P=4\).
Each input had three warm-up calls and 11 timed batches
of ten calls. The median of the eight input-level median times was
approximately 0.028, 0.257, and 3.13 ms, respectively. These are retained
measurements of the unchanged formation implementation; they exclude
data generation, model construction, and scheduling. They do not
establish the end-to-end speedup considered in
Section~\ref{sec:common-budget}.

\section{Proofs for the size limit and asymptotic sharpness}
\label{app:cap-growth}

\subsection{A family of synchronized queues}

Fix \(L\ge2\), \(f=\hF\), \(s=\hS>f\), \(\Delta=s-f\), and
\(\delta>f\). Choose integers \(n\ge p\ge2\) and put
\[
 d=\min\{\delta,Lf\},\qquad e=d-f>0,\qquad N=Ln.
\]
Each approach has \(n\) vehicles. The first \(p\) arrive at intervals
of \(d\), and the remaining vehicles arrive at intervals of \(f\).
Specifically, for every approach \(l\),
\begin{equation}
 r_{l,i+1}=if+\min\{i,p-1\}e,\qquad 0\le i<n.
 \label{eq:cap-arrivals}
\end{equation}
All gaps pass the threshold test. Under Proposed Platoon with maximum platoon size \(P=p\), the first
platoon on each approach contains exactly \(p\) vehicles. Under Headway-based Platoon, each approach forms a single platoon. We derive a common
lower bound on the loss for these two partitions.

\paragraph{Platoon-constrained optimum}
Number positions in the passing sequence from \(u=0\) to \(N-1\).
Under either partition the first \(p\) vehicles must come from one
approach, so they pass at times \(0,d,\ldots,(p-1)d\) under the
earliest passing recursion. All subsequent headways are at least
\(f\), with an additional \(\Delta\) per switch. The first \(u+1\)
positions require at least \(\lfloor u/n\rfloor\) switches because
each approach supplies only \(n\) vehicles. All switches occur after
the first \(p\) vehicles. Thus every feasible grouped sequence has
passing times at least
\begin{equation}
 T_u=uf+\min\{u,p-1\}e+\lfloor u/n\rfloor\Delta .
 \label{eq:cap-profile}
\end{equation}
Serving one entire approach at a time attains these times.
The first approach passes at its releases. By its last passage all
other vehicles have been released, since the queues have identical
release vectors. Each subsequent approach then takes one switch and
\(n-1\) following headways. Hence \(F_\Pi^*(r)=\sum_u T_u\).

\paragraph{A feasible vehicle-level sequence}
Set \(b=\lceil\sqrt p\rceil\) and \(M=\lceil p/b\rceil\).
Visit the approaches in order \(1,\ldots,L\) for \(M\) rounds.
On each visit take the next \(b\) vehicles, stopping at vehicle
\(p\) on the last round. Then serve the remaining \(n-p\) vehicles
on each approach in the same approach order, one approach at a time.
This sequence preserves FIFO throughout. Larger visits allow fewer
switches but increase the time spent waiting for vehicles in the
first visit. Choosing \(b\) of order \(\sqrt p\) balances these costs.

Let \(x_u\) be the release at position \(u\) of this sequence.
In round \(a\), counting from zero, the vehicle at offset \(j\)
within a visit has index \(ab+j+1\) on its approach, with
\(0\le j<b\) and \(ab+j<p\). Its position satisfies \(u\ge aLb+j\).
Since \(d\le Lf\),
\[
 x_u-uf\le (ab+j)d-(aLb+j)f
       =ab(d-Lf)+je\le(b-1)e.
\]
For offset \(0\le j<n-p\) in the remaining part of an approach,
\(u\ge Lp+j\) and
\[
 x_u=(p-1)d+(j+1)f\le (Lp+j)f\le uf.
\]
Write \(S_u\) for the number of switches through position \(u\).
There are at most \(L(M+1)\) visits including the final queues.
Unrolling Eq.~\eqref{eq:completion-recursion} gives the trial passing time
\begin{align}
 C^{\rm trial}_u
 &=uf+S_u\Delta+\max_{0\le v\le u}\{x_v-vf-S_v\Delta\}\notag\\
 &\le uf+E_p,\qquad
 E_p=(b-1)e+\bigl[L(M+1)-1\bigr]\Delta .
 \label{eq:cap-trial}
\end{align}
For fixed headways, \(\delta\) and \(L\), both \(b\) and \(M\)
are \(O(\sqrt p)\), so \(E_p=O(\sqrt p)\) uniformly in \(n\).

\paragraph{Comparison of the two schedules}
The two sequences contain the same vehicles, so their release sums
agree even when individual positions differ. The trial sequence
bounds the unrestricted minimum from above. Dropping the nonnegative
switch term in Eq.~\eqref{eq:cap-profile} gives
\begin{align}
 G(\Pi;r)&\ge \frac{1}{N}\sum_{u=0}^{N-1}(T_u-C^{\rm trial}_u)\notag\\
 &\ge \frac{e}{N}\sum_{u=0}^{N-1}\min\{u,p-1\}-E_p
 =\left(1-\frac{p}{2N}\right)(p-1)e-E_p .
 \label{eq:cap-witness}
\end{align}

\subsection{Consequences for the two scans}

\begin{proof}[Proof of Proposition~\ref{prop:cap-necessity}]
If \(\delta\le f\), Lemma~\ref{lem:zero-loss} applies without a size
restriction. For \(\delta>f\), take \(n=p\) in
Eq.~\eqref{eq:cap-witness}. Both scans form one platoon per approach.
Their loss is at least
\[
 \left(1-\frac{1}{2L}\right)(p-1)e-E_p.
\]
Here \(e=\min\{\delta,Lf\}-f>0\) is fixed. As \(p\to\infty\), this
expression grows linearly, proving unbounded loss for Headway-based Platoon. Taking \(p=P\) gives a linear lower bound on \(W_{L,P}\) for
all sufficiently large \(P\). Theorem~\ref{thm:policy-bound} supplies
the upper bound \((P-1)(\delta-f)\), also linear in \(P\).
\end{proof}

\begin{proof}[Proof of Theorem~\ref{thm:cap-growth}]
Fix \(f<\delta\le Lf\), so \(d=\delta\). For each \(P\ge2\)
set \(p=P\) and \(n=P^2\). Then \(N=LP^2\) and
\((p-1)e=H(\delta,P)\). Equation~\eqref{eq:cap-witness} and
Theorem~\ref{thm:policy-bound} imply
\[
 0\le H(\delta,P)-W_{L,P}(\delta)
 \le \frac{H(\delta,P)}{2LP}+E_P=O(\sqrt P).
\]
Dividing by \(H(\delta,P)\), which grows linearly in \(P\), proves
the ratio limit. For any fixed \(\delta>f\), take
\(L_0=\lceil\delta/f\rceil\ge2\). Since
\[
 W_{L_0,P}(\delta)\le\sup_{L\ge2}W_{L,P}(\delta)\le H(\delta,P),
\]
the ratio limit also holds over all finite approach counts.
\end{proof}

\section{Rolling controls and additional results}
\label{app:rolling-detail}

\subsection{Original zero-lead experiment and exact reference}

Table~\ref{tab:original-control} preserves the original five-minute
experiment. Its eight workers each handled one seed. The repeated
controls in Section~\ref{sec:rolling} use the same 24 streams under
the new workload. The new runs also treat block starts within
\(10^{-9}\) s of the next activation as belonging to the next update
to avoid floating-point ambiguity at a boundary. We retain the
recorded commitments for the original controls and analyze the two
experiments separately.

\begin{table}[!htbp]
\centering
\caption{Original zero-lead controls. Exact gives the common waiting
time with exact decisions at each update, lexicographic ties and no
fallback. NP, HP, and PP denote the original timed Gurobi runs for
Non-Platoon, Headway-based Platoon and Proposed Platoon, respectively.}
\label{tab:original-control}
\small
\begin{tabular}{rrrrrrrrr}
\toprule
& & \multicolumn{4}{c}{\(W(300)\) (s/arrival)} &
\multicolumn{3}{c}{Fallback (\%)}\\
\cmidrule(lr){3-6}\cmidrule(lr){7-9}
Veh/s & \(B\) (ms) & Exact & NP & HP & PP & NP & HP & PP\\
\midrule
\originalcontrol
\bottomrule
\end{tabular}
\end{table}

For the exact reference we use integer milliseconds for passage times
and compare Eq.~\eqref{eq:rolling-exact} with the direct recursion on
every whole-approach order. The two procedures agreed on all 16,920
nonempty updates. Vehicle identities and passing times agreed across
all three rules in all 96 stream--deadline combinations. The reference
fixes activation times without measuring its own computation time.
At 0.8 vehicles/s and 20 ms, the original Gurobi controller using Proposed Platoon
reduced waiting from 42.79 to 22.64 s per arrival (47.1\%) relative
to the original vehicle-level MILP. The exact reference yielded
16.73 s for all three rules. The observed 47.1\% difference thus
depends on the timed implementations and their execution policies.

\subsection{Exact comparisons on common states}

At each of the 56 sampled updates per stream, we keep the original
vehicle-level commitments and add uncommitted vehicles with
\(r_i\le t+\tau\). The last sampled update is at 275 s, so all
required releases lie in the original records. We enumerate schedules
offline for each fixed partition using integer representations of the
recorded binary times. At block boundaries, two prefixes with the same
completed counts and last approach have identical remaining choices
and headways into any common continuation. If one prefix finishes no later
and has no larger sum of passing times,
the maximum recursion ensures it can complete that continuation with
no larger objective. We can therefore discard the other prefix.
Full enumeration without this pruning gave the same three optima on
all 815 batches of 2--8 vehicles. The example with a six-vehicle
platoon uses seed 62005 at 0.8 vehicles/s and \(t=15\) s.

\subsection{Other demand levels and response times}

Table~\ref{tab:preview-lower} reports the two lower demand levels in
the new experiment. Table~\ref{tab:preview-timing} separates model
preparation from optimization at high demand. A controller can retain
an on-time incumbent even if the solver finishes late. Conversely,
delivery of a feasible plan does not certify optimality. The fallback
is a prescribed action in the simulation. The clock measures delivery
of a validated MILP plan and excludes execution of the fallback.

\begin{table}[!htbp]
\centering
\renewcommand{\arraystretch}{0.96}
\caption{Five-minute results at low and intermediate demand in the
new runs. The observation lead \(\tau\) is in seconds. Method labels
and averaging follow Table~\ref{tab:window}.}
\label{tab:preview-lower}
\small
\begin{tabular}{rrrrrrrrr}
\toprule
& & & \multicolumn{3}{c}{\(W(300)\) (s/arrival)} &
\multicolumn{3}{c}{Fallback (\%)}\\
\cmidrule(lr){4-6}\cmidrule(lr){7-9}
Veh/s & \(\tau\) & \(B\) (ms) & NP & HP & PP & NP & HP & PP\\
\midrule
\previewlower
\bottomrule
\end{tabular}
\end{table}

\begin{table}[!htbp]
\centering
\renewcommand{\arraystretch}{0.96}
\caption{Means per nonempty update at 0.8 vehicles/s and 100 ms.
\(N\) and \(K\) count visible uncommitted vehicles and scheduling
units. Times are in milliseconds. Formation includes the service
floors. Checks include callback work that overlaps optimization.
Response measures elapsed time through final processing.}
\label{tab:preview-timing}
\small
\setlength{\tabcolsep}{4pt}
\begin{tabular}{rlrrrrrrr}
\toprule
\(\tau\) (s) & Rule & \(N\) & \(K\) & Formation & Build & Optimize & Checks & Response\\
\midrule
\previewtiming
\bottomrule
\end{tabular}
\end{table}
\FloatBarrier

\ifelsevierclass
\bibliographystyle{elsarticle-harv}
\else
\bibliographystyle{plainnat}
\fi
\bibliography{references}

\end{document}